\documentclass[11pt,titlepage]{article}

\DeclareMathAlphabet{\mybm}{OT1}{ptm}{b}{it}

\usepackage{mathptmx}
\usepackage{euscript}
\usepackage{latexsym}
\usepackage{amsmath}
\usepackage{amsfonts}
\usepackage{amssymb}
\usepackage{ulem}
\usepackage{amsthm}

{\theoremstyle{remark} 
}

{\theoremstyle{definition} 

}

\newcommand{\BIBO}{{\small \BIBO}}

\newcommand{\sgn}{ \, \text{\rm sgn}}

\newcommand{\dlim}{\stackrel{\raisebox{-0.06in}{$\scriptscriptstyle D$\,}}{\rightarrow}}

\newcommand{\linfty}{\rightarrow \infty}
\newcommand{\lzero}{\rightarrow 0}

\newcommand{\eq}{\begin{eqnarray*}}
\newcommand{\eqq}{\end{eqnarray*}}
\newcommand{\eqn}{\begin{eqnarray}}
\newcommand{\eqqn}{\end{eqnarray}}

\newcommand{\eqb}{\begin{align*}}
\newcommand{\eqqb}{\end{align*}}

\newcommand{\diag}{\mathrm{diag}}
\newcommand{\tr}{\mathrm{tr}}
\newcommand{\N}{\mathrm{N}}

\newcommand{\eqna}{\begin{align}}
\newcommand{\eqqna}{\end{align}}

\newcommand{\vect}{\mathrm{vec}}

\newcommand{\bA}{\mathbf{A}}
\newcommand{\bB}{\mathbf{B}}
\newcommand{\bD}{\mathbf{D}}

\newcommand{\bI}{\mathbf{I}}

\newcommand{\bS}{\mathbf{S}}

\newcommand{\bU}{\mathbf{U}}
\newcommand{\bV}{\mathbf{V}}

\newcommand{\be}{\mathbf{e}}

\newcommand{\bx}{\mathbf{x}}
\newcommand{\by}{\mathbf{y}}

\newcommand{\bbR}{\mathbb{R}}

\newcommand{\0}{{\bf 0}}

\newcommand{\cM}{\EuScript{M}}

\newcommand{\al}{\alpha}

\newcommand{\ep}{\epsilon}

\newcommand{\om}{\omega}
\newcommand{\Om}{\Omega}
\newcommand{\sig}{\sigma}

\newcommand{\Del}{\Delta}

\newcommand{\bmep}{\pmb{\epsilon}}
\newcommand{\bmdel}{\pmb{\delta}}
\newcommand{\bmbeta}{\pmb{\beta}}

\newcommand{\bmzeta}{\pmb{\zeta}}

\newcommand{\bLam}{\pmb{\Lambda}}
\newcommand{\bSig}{\pmb{\Sigma}}

\usepackage{graphicx}
\usepackage{float}
\usepackage{caption}
\usepackage{subcaption}
\usepackage{booktabs}
\usepackage{amsmath}
\usepackage{enumerate}
\usepackage{natbib}
\usepackage{amsmath}
\usepackage{url} 

\begin{document}

\title{Trigonometric Quantile Regression With Missing Values \\ and Its Impact on Quantile Spectral Analysis}

\author{Ta-Hsin Li\footnote{Formerly affiliated with IBM T. J. Watson Research Center, Yorktown Heights, NY 10598-0281.} \\ Email: thl024@outlook.com}

\date{December 20, 2026}

\maketitle

\begin{abstract}
The quantile spectrum  is a recently proposed  statistical method for spectral analysis of time series. Among its main advantages over the conventional covariance-based spectrum is its ability to detect certain nonlinear serial dependence.  Trigonometric quantile regression (TQR) plays an important role in quantile spectral analysis. This article contributes to the further development of the quantile spectral analysis methodology by highlighting and demonstrating the ability of TQR to accommodate missing values without resorting to imputation. In particular, the article shows that the asymptotic distribution of the TQR solution is not affected by removing the instances with missing values from TQR as long as the missing values are randomly located and their number 
is deterministic and grows with the length of the time series at a slower pace than its square root. 
The article also reports the result of a simulation study on a TQR-based autoregression (AR) estimator of the quantile spectrum,  which shows that simply removing the missing values from TQR can produce competitive AR estimates in comparison with filling the missing values by exponentially weighted moving average or ARMA-based Kalman filter. The article provides a real-data example where TQR is employed in calendar-based cycle analysis of financial time series.

\vspace{1in}

\end{abstract}

\section{Introduction}

Many statistical methods for time series analysis become invalid when encountered with missing values. 
A case in point is the  periodogram. By definition, the periodogram
of a time series $\{ y_t: t=1,\dots,n\}$ is given by $I_n(\om) := n^{-1} |\sum_{t=1}^n y_t \exp(-i\om t)|^2$ 
$(i := \sqrt{-1}$), where $\om$ takes values in the set of $n$ Fourier frequencies $\Om_n := \{ 2\pi k/n: k=0,1,\dots,n-1\}$. The periodogram can be computed  by fast Fourier transform (FFT)  or by directly summing $y_t \exp(-i\om t)$ over $t \in \{1,\dots,n\}$ for each $\om \in \Om_n$. These computational procedures are not applicable when some values of the series are missing. An $n$-point FFT algorithm  requires that the data be regularly spaced with length equal to $n$. Dropping missing values from FFT violates this requirement. Similarly, restricting the sum of $y_t \exp(-i\om t)$ to nonmissing values is equivalent to  replacing all missing values with zero, which is often unjustifiable. 

A simple remedy to the missing value problem is to impute the missing values by moving averages under 
the assumption that the complete series progresses sufficiently smoothly with time. 
More advanced methods try to predict the missing values by employing 
sophisticated models, such as Kalman filters and neural networks, that require 
additional work of model fitting and validation. In any case, the result of subsequent statistical analysis
depends on the quality of the imputed values.

Besides the original data, the periodogram can also be computed after the time series is subjected 
to a monotone transformation of the form $\psi(y_t - c)$. Examples include (a) the periodogram of the power-transformed series with $\psi(y) := \sgn(y) | y|^{p-1}$ ($1 \le p \le 2)$ and with $c$ being the minimizer of $\sum_{t=1}^n |y_t -c |^p$; (b) the periodogram of Huber's $\psi$-transformed 
series with $\psi(y) := y I(|y|\le a) + a \sgn(y)  I(|y| > a)$ for some constant $a > 0$, where  $I(\cdot)$ denotes the indicator function, and with $c$ satisfying $\sum_{t=1}^n \psi(y_t-c) = 0$; and (c) the periodogram of quantile-crossing series with $\psi(y) := I(y \le 0)$  and with
 $c$ being the sample $\al$-quantile of $\{ y_t: t=1.\dots,n\}$ for some constant $\al \in (0,1)$. 
The power-transformed series is closely related to the $L_p$-periodogram discussed in Li (2008; 2010) and the $k$-th power expectile periodogram discussed in Chen et al.\ (2026a) and Chen et al.\ (2026b). The Huber's $\psi$-transformed series
is closely related to the $M$-periodogram discussed by Katkovnik (1998) and Fajardo et al.\ (2018). 
The quantile-crossing series is the subject of investigation by Davis and Mikosch (2009), 
Hagemann (2013), Dette et al.\ (2014), Goto et al.\ (2022), and Li (2025).
Unlike the conventional periodogram which is computed from the original series $\{ y_t \}$, these alternative periodograms computed after nonlinear transformation are able to handle heavy-tailed distributions or detect certain nonlinear serial dependence of $\{ y_t \}$. However, the problem of missing values remains a challenge to these periodograms as much as
to the conventional periodogram.

The quantile-crossing series is of particular interest in this article, because a scaled 
version of its spectrum, called the quantile spectrum, can be estimated by a quantile-regression-based method which not only carries additional information about the marginal distribution but also accommodates missing values  automatically without resorting to imputation. This method, discussed in Li (2008; 2012; 2026a; 2026b), 
employs trigonometric quantile regression (TQR) to construct the so-called quantile discrete Fourier transform (QDFT) which leads to the quantile periodogram (Li 2012) and enables quantile spectrum estimation by, for example, an autoregression (AR) method (Chen et al,\ 2021;  Jim\'{e}nez-Var\'{o}n et al.\ 2024).
 
  In the presence of missing values, the TQR problem can be modified by simply dropping the instances with missing values from the problem formulation. This treatment of missing values does not alter the way in which the QDFT is calculated from the TQR solution except for a scaling factor, and the aforementioned AR estimator of the quantile spectrum can be derived from the resulting QDFT as usual through the quatile series (QSER). In this article, we show that the impact of missing values on the asymptotic distribution of the TQR solution diminishes when the sample size $n$ grows without bound while the number of missing values is fixed or grows with $n$ at a suitably slower rate. We also show through simulations that for finite sample sizes the accuracy of the AR estimator of the quantile spectrum remains competitive when the missing values are simply removed from TQR in comparison with when the missing values are imputed by exponentially weighted moving averages or ARMA-based Kalman filter predictions.

The remainder of this article is organized as follows. Section~2 reviews the TQR method and its relationship with the quantile spectrum and its role in the quantile periodogram and the AR estimator of the quantile spectrum. Section~3 discusses the situation with missing values and their impact on the asymptotic distribution of the TQR solution.
Section~4 presents the result of the simulation study regarding the impact of missing values on the accuracy of the AR estimator of the quantile spectrum
for finite sample sizes. Section~5 presents an example where TQR is employed to detect cyclical patterns in financial time series with missing values. Section~6 offers some concluding remarks. Appendix contains the result of an additional simulation example of quantile spectrum estimation.

\section{Trigonometric Quantile Regression}

Let $\{ y_t: t=1,\dots,n\}$ be a real-valued time series of length $n \gg 1$.
For fixed $\al \in (0,1)$ and $\om \in (0,\pi)$, consider the
trigonometric quantile regression  (TQR) problem
\eqn
\hat{\bmbeta}_n(\om,\al) := \arg \min_{\bmbeta \in \bbR^3}
\sum_{t=1}^n \rho_\al(y_t - \bx_t^T(\om) \bmbeta ),
\label{tqr}
\eqqn
where $\bx_t(\om) := [1,\cos(\om t),\sin(\om t)]^T$ is the trigonometric regressor with frequency $\om$
and $\rho_\al(y) := \al y I(y > 0) - (1-\al) y I(y \le 0)$ is the objective function of quantile regression 
at quantile level $\al$
(Koenker 2005).

When $\{ y_t \}$ is generated by a stationary random process with probability distribution function
$F(\cdot)$ and probability density function $\dot{F}(\cdot) > 0$, let $Q(\cdot) := F^{-1}(\cdot)$ denote the quantile function of $y_t$ and $F_{\tau}(\cdot,\cdot)$ denote the bivariate distribution function of $(y_t, y_{t-\tau})$ 
$(\tau = 0,\pm 1,\dots)$. Furthermore, let 
\eq
\eta(\al) & := & \sqrt{\al(1-\al)} \, \dot{Q}(\al),  \label{eta} \\
r(\tau,\al) &  := & \{ F_\tau(Q(\al),Q(\al)) - \al^2\}/\{\al(1-\al)\}. \label{r}
\eqq
Assume that $\{ r(\tau,\al): \tau=0,\pm 1,\dots \}$ is absolutely summable such that
\eq
h(\om,\al)   : =  \sum_{\tau=-\infty}^\infty r(\tau,\al) \exp(-i \om \tau) > 0
\eqq
for all $\om \in [0.\,2\pi)$. Note that the function $\dot{Q}(\cdot)$ is also known as the quantile 
density  (Parzen 2004). Because $F(Q(\al)) = \al$, differentiating on both sides of this equation with respect to $\al$ gives $\dot{F}(Q(\al))\, \dot{Q}(\al) = 1$. This identity implies that $\dot{Q}(\al) = 1/\dot{F}(Q(\al))$.
Also note that the sequence $\{ r(\tau,\al): \tau=0,\pm1,\dots\}$ is nothing but
the autocorrelation function of the quantile-crossing  process $\{I(y_t \le Q(\al))\}$ and the function
$h(\cdot,\al)$ is the corresponding normalized spectrum.

Under suitable conditions (Li 2008; 2012), it can be shown that as $n \linfty$, 
\eqn
\sqrt{n} ( \hat{\bmbeta}_n(\om,\al) - \bmbeta_0(\al)) \dlim N(\0,\bV(\om,\al)),
\label{clt}
\eqqn
where $\bmbeta_0(\al) := [Q(\al),0,0]^T$ and $\bV(\om,\al) :=  \diag\{\eta^2(\al), 2 q(\om,\al), 2 q(\om,\al)\}$ with
\eqn
q(\om,\al) : = \eta^2(\al) \, h(\om,\al) = \eta^2(\al)  \sum_{\tau=-\infty}^\infty r(\tau,\al) \exp(-i \om \tau).
\label{qspec0}
\eqqn
The function $q(\om,\al)$  in (\ref{qspec0}) is called the quantile spectrum (Li 2012). This quantity carries not only the information about the serial dependence through the quantile-crossing spectrum $h(\om,\al)$, which is invariant to the marginal distribution, but also the information about the marginal distribution through the scaling factor $\eta^2(\al)$, which is invariant to the serial dependence. The structure of the covariance matrix 
$\bV(\om,\al)$ implies that the second and third elements of $\hat{\bmbeta}_n(\om,\al)$, denoted as 
$\hat{\beta}_{1}(\om,\al)$ and $\hat{\beta}_{2}(\om,\al)$, are asymptotically independent normal random variables with mean 0 and variance $2 q(\om,\al)$. 

\subsection{Quantile Periodogram and Quantile Spectrum}

The TQR solution given by (\ref{tqr}) can be employed to construct the so-called quantile periodogram (Li 2012).  Toward that end,
let $\hat{\bmbeta}_n(\om,\al) := [\hat{\beta}_1(\om,\al),\hat{\beta}_2(\om,\al),\hat{\beta}_3(\om,\al)]^T$.
Then, as a function of $\om$ and $\al$, the quantile periodogram takes the form
\eqn
Q_n(\om,\al) := (n/4) \{ \hat{\beta}_2^2(\om,\al) + \hat{\beta}_3^2 (\om,\al) \}.
\label{qper}
\eqqn
This function can be extended to include the case of $\om=0$ and $\pi$ with a suitable modification to the regressor, i.e., $\bx_t(0) := 1$ for $\om = 0$ and $\bx_t(\pi)  := [1,\cos(\pi t)]^T$ for $\om = \pi$.  It can also be extended periodically to yield a $2\pi$-periodic function with respect to $\om \in \bbR$.
The quantile periodogram serves as an alternative to the conventional periodogram with the capability of 
revealing certain nonlinear dynamics such as stochastic variability that cannot be detected 
by the correlation-based conventional periodogram.

The asymptotic normality of $\hat{\bmbeta}_n(\om,\al)$ shown in (\ref{clt}) implies that 
$Q_n(\om,\al)$ is asymptotically distributed as an exponential random variable with mean equal to
$q(\om,\al)$ defined by (\ref{qspec0}). This result is analogous to the classical theory of the conventional periodogram where the power spectrum is in place of the quantile spectrum as the mean of the asymptotic exponential distribution. It is this result that  inspires the use of TQR as the basis for 
quantile spectrum estimation (Li 2026a; 2026b).

\subsection{Quantile Spectrum Estimation by Autoregression}

The TQR solution given by (\ref{tqr}) can also be employed to construct the so-called quantile discrete Fourier 
transform (QDFT) (Li 2026a) which facilitates  the quantile spectral analysis.  For any $\om \in [0,2 \pi)$, define
\eqn
Z_n(\om,\al) := 
\left\{
\begin{array}{ll}
n \hat{\beta}_1(0,\al) & \text{if $\om=0$,} \\
n \hat{\beta}_2(\pi,\al) & \text{if $\om = \pi$,} \\
(n/2) \{ \hat{\beta}_2(\om,\al) - i \hat{\beta}_3(\om,\al) \} & \text{otherwise}.
\end{array}
\right.
\label{qdft}
\eqqn
In this expression, $\hat{\beta}_1(0,\al)$ is the TQR solution with $\bx_t(0)  := 1$ (i.e., the sample $\al$-quantile) and $\hat{\beta}_2(\pi,\al)$ is the second coefficient in the  TQR solution with $\bx_t(\pi)  := [1,\cos(\pi t)]^T$.
With this notation, the quantile periodogram in (\ref{qper}) can be rewritten as
\eqn
Q_n(\om,\al) = n^{-1} | Z_n(\om,\al)|^2. 
\label{qper2}
\eqqn
Let $\Om_n$ denote the set of $n$ Fourier frequencies in the interval $[0,2\pi)$. Then, 
the $n$-point series $\{ Z_n(\om,\al): \om \in \Om_n\}$ is called the QDFT 
of  $\{ y_t: t=1,\dots,n\}$ at quantile level $\al$. The $n$-point inverse Fourier transform of the QDFT, given by
\eqn
y_t(\al) := n^{-1} 
\sum_{\om \in \Om_n} 
Z_n(\om,\al) \exp(i t\om) \quad (t=1,\dots,n),
\label{qser}
\eqqn
is called the quantile series (QSER) at quantile level $\al$. Fitting an autoregressive (AR) model to the QSER produces the AR estimator of the quantile spectrum.

To include the multivariate case in the presentation of the AR estimator, 
consider the time series $\{ \by_t \} \subset \bbR^d$ $(d \ge 1)$ with $\by_t := \vect[ y_{k,t} ]_{k=1}^d$,
let $Q_k(\al)$ and $\eta_k(\al)$ be the counterpart of $Q(\al)$ and $\eta(\al)$ for the $k$th  series $\{ y_{k,t} \}$  $(k=1,\dots,d)$
and let $r_{kk'}(\tau,\al)$ be the cross autocorrelation function between the quantile-crossing
processes $ \{ I(y_{k,t} \le Q_k(\al)) \}$ and $ \{ I(y_{k',t} \le Q_{k'}(\al)) \}$ $(k,k'=1,\dots,d)$, which
can be expressed as 
\eq
 r_{kk'}(\tau,\al) = \{ F_{kk',\tau}(Q_k(\al),Q_{k'}(\al)) - \al^2\}/\{\al(1-\al)\},
\eqq
where $F_{kk',\tau}(\cdot,\cdot)$ is the bivariate distribution function of $(y_{k,t},y_{k',t-\tau})$. With this notation, the quantile spectrum matrix, or simply the quantile spectrum, 
of $\{ \by_t \}$ can be written as $\bS(\om,\al)  := [q_{kk'}(\om,\al)]_{k,k'=1}^d$ with
\eqn
q_{kk'}(\om,\al)  :=\eta_k(\al) \eta_{k'}(\al) \sum_{\tau=-\infty}^\infty r_{kk'}(\tau,\al) \exp(-i \om \tau)
\quad (k,k'=1,\dots,d).
\label{qspec}
\eqqn
This quantity is the mean of the joint asymptotic normal distribution of the TQR solutions obtained from  
$\{ y_{k,t}: t=1,\dots,n\}$ for $k=1,\dots,d$ (Li 2014, p.\ 557). Similar to the conventional cross-spectrum
$q_{kk'}(\om,\al)$ with $k \ne k'$ is a complex-valued function, of which the real part is known as the co-spectrum and the imaginary part is called the quadrature-spectrum.

For each series $\{ y_{k,t}: t=1,\dots,n \}$ $(k=1,\dots,d)$, the QDFT can be derived from TQR as in the univariate case. So can the QSER from the QDFT. Let $\{ \by_t(\al): t=1,\dots,n\}$ denote the resulting $d$-dimensional QSER at quantile level $\al$. Then, the $p$th-order AR estimator of  the quantile spectrum $\bS(\om,\al)$ takes the form 
\eqn
\hat{\bS}(\om,\al)
:= \hat{\bA}^{-1}(\om,\al) \hat{\bV}(\al) \hat{\bA}^{-1}(-\om,\al) \quad \forall \om \in [0,2\pi),
\label{sar}
\eqqn
where $\hat{\bA}(\om,\al) := \bI - \sum_{\tau=1}^p \hat{\bA}_\tau(\al) \exp(- i\om \tau)$. In this expression,
the AR coefficients $\{ \hat{\bA}_\tau(\al): \tau=1,\dots,p\}$ and the AR residual covariance matrix 
$\hat{\bV}(\al)$ can be obtained from the QSER $\{ \by_t(\al): t=1,\dots,n\}$ by solving the Yule-Walker
equations formed by the autocovariances of the QSER, and the order $p$ can be determined by  an order selection criterion such as AIC or BIC (Brockwell and Davis 1991; L\"{u}tkepohl 1993).

\section{Trigonometric Quantile Regression With Missing Values}

In  situations where some values in the time series 
are not available for various reasons, the TQR problem in (\ref{tqr}) can be
modified by simply dropping the instances with missing values and reformulating the problem using the remaining instances with nonmissing values.
Let $\{ y_{t_j}: j=1,\dots,\nu\}$ denote the set of nonmissing values with $\nu \gg 1$ and $\{ t_j : j=1,\dots,\nu\} \subset \{1,\dots,n\}$. Then, the modified TQR problem can be stated as 
\eqn
\hat{\bmbeta}_n(\om,\al) := \arg \min_{\bmbeta \in \bbR^3}
\sum_{j=1}^\nu \rho_\al(y_{t_j} - \bx_{t_j}^T(\om) \bmbeta ).
\label{tqr2}
\eqqn
Note that dropping missing values from TQR does not mean that the missing values are treated as zeros. 
In fact, the missing values can be viewed as being replaced in effect by the interpolations produced by a trigonometric  function that best fits the nonmissing values in quantile regression.

The presence of missing values alters the finite sample properties of the TQR solution in nontrivial ways that depend on their number and location. For large sample sizes, does the impact of missing values on the asymptotic property of the TQR solution in (\ref{clt}) diminish as $n \linfty$? The answer of course depends on the characteristics of the missing values in relation with $\{ y_t \}$ and $\{ \bx_t(\om) \}$ as well as the number of missing values in relation with $n$. An affirmative answer is expected in  the simple case where the location of missing values is nonrandom and the number of  missing values is fixed as $n \linfty$.
In this article, we focus  on the situation where the location of missing values is either deterministic or random but  independent of $\{ y_t \}$ and where the number of missing values, denoted by $m := n - \nu$, is nonrandom but possibly increases with $n$. We provide a sufficient condition on the growth rate of $m$ relative to $n$, i.e., 
\eqn
m/\sqrt{n} \lzero \quad \text{as $n \linfty$},
\label{m}
\eqqn
which ensures that
the asymptotic normality in (\ref{clt}) remains valid.  This condition includes the scenario where $m$ is fixed as $n$ grows as well as the case where $m$ increases with $n$ but at a slower rate  than $\sqrt{n}$.
It excludes the scenario in which the percentage of missing values is fixed as $n$ increases.

\subsection{Least-Squares Regression}

To motivate the analysis, let us first consider the  analogous problem of trigonometric least-squares regression 
(TLSR) with missing values:
\eq
\hat{\bmbeta}_n(\om) := 
 \arg \min_{\bmbeta \in \bbR^3}
\sum_{j=1}^\nu (y_{t_j} - \bx_{t_j}^T(\om) \bmbeta)^2.
\eqq
 Unlike TQR, the TLSR problem has a closed-form solution
\eq
\hat{\bmbeta}_n(\om)  
= \bigg(\sum_{j=1}^\nu \bx_{t_j}(\om) \bx_{t_j}^T(\om) \bigg)^{-1} 
\bigg(\sum_{j=1}^\nu \bx_{t_j}(\om) y_{t_j}  \bigg).
\eqq
With $\mu$ denoting the mean of $\{ y_t\}$, let
\eqn
\bmbeta_n(\om)  := \bigg( \sum_{j=1}^\nu  \bx_{t_j}(\om) \bx_{t_j}^T(\om) \bigg)^{-1} 
\bigg( \sum_{j=1}^\nu \bx_{t_j}(\om)  \bigg) \mu. 
\label{bias0}
\eqqn
Then, we can write
\eqn
\sqrt{n} (\hat{\bmbeta}_n(\om)  - \bmbeta_n(\om))
 = \bigg( n^{-1} \sum_{j=1}^\nu \bx_{t_j}(\om) \bx_{t_j}^T(\om) \bigg)^{-1} 
\bigg( n^{-1/2} \sum_{j=1}^\nu \bx_{t_j}(\om) (y_{t_j} -\mu) \bigg).
\label{ls}
\eqqn
This explicit expression  makes the analysis much easier.

First, consider the case with complete data where $\{ t_j: j=1,\dots,\nu\} = \{1,\dots,n\}$ and $\nu = n$. In this case,
(\ref{bias0}) becomes
\eqn
\bmbeta_n(\om)  = \bigg( \sum_{t=1}^n \bx_t(\om) \bx_t^T(\om) \bigg)^{-1} 
\bigg( \sum_{t=1}^n \bx_t(\om)   \bigg) \mu
\label{bias00}
\eqqn
and (\ref{ls}) becomes
\eqn
\sqrt{n} (\hat{\bmbeta}_n(\om)  - \bmbeta_n(\om))
 = \bigg( n^{-1} \sum_{t=1}^n \bx_{t}(\om) \bx_{t}^T(\om) \bigg)^{-1} 
\bigg( n^{-1/2} \sum_{t=1}^n \bx_{t}(\om) (y_{t} -\mu) \bigg).
\label{ls2}
\eqqn
Let $\bD := \diag\{1,1/2,1/2\}$ and $ \be := [1,0,0]^T$. Then, for fixed $\om \in (0,\pi)$,
the asymptotic orthogonality of trigonometric series (Li 2014; Lemma 12.1.4b and 12.1.5a) gives
\begin{gather}
n^{-1} \sum_{t=1}^n \bx_t(\om) \bx_t^T(\om)  = \bD  + O(n^{-1}), \label{D} \\
n^{-1} \sum_{t=1}^n \bx_t(\om) = \be + O(n^{-1}). \label{e}
\end{gather}
These expressions also hold without the error terms when $\om$ is a Fourier frequency.
Substituting (\ref{D}) and (\ref{e}) in (\ref{bias00}) yields
\eq
\bmbeta_n(\om)  =(\bD + o(1))^{-1} ( \be + O(n^{-1})) \mu =  (\be + O(n^{-1})) \mu.
\eqq
Let $\bmbeta_0 := \be \mu = [\mu,0,0]^T$. Then, the left-hand side of (\ref{ls2}) can be written as
\eqn
\sqrt{n} ( \hat{\bmbeta}_n(\om)  - \bmbeta_n(\om))
= \sqrt{n} ( \hat{\bmbeta}_n(\om)  - \bmbeta_0) + O(1/\sqrt{n}).
\label{bias}
\eqqn
Furthermore, assume that $\{ y_t \}$ is a stationary process with finite variance $\sig^2 > 0$ and absolutely summable autocorrelation function $\{ r(\tau): \tau=0,\pm1,\dots\}$
satisfying $h(\om) := \sum_{\tau=-\infty}^\infty r(\tau) \exp(-i\om\tau) > 0$ for all $\om$. Then, under suitable conditions (e.g., Peligrad and Utev 1997, Theorem 2.2), we have 
\eqn
n^{-1/2} \sum_{t=1}^n \bx_t(\om)  (y_t-\mu)  \dlim N(\0,\bU(\om)),
\label{clt0}
\eqqn
where $\bU(\om) :=  \diag\{\sig^2 , f(\om)/2,f(\om)/2\}$, with $f(\om) := \sig^2 h(\om)$ being
the conventional power spectrum of $\{ y_t \}$. Combining  (\ref{clt0}) with (\ref{ls2}), (\ref{D}),  and (\ref{bias})  leads to
\eqn
\sqrt{n} (\hat{\bmbeta}_n(\om)  - \bmbeta_0) 
\dlim N(\0, \bV(\om)),
\label{clt1}
\eqqn
where $\bV(\om) := \bD^{-1} \bU(\om) \bD^{-T}=  \diag\{\sig^2,2f(\om),2f(\om)\}$. This result is the counterpart of (\ref{clt}) for least-squares regression.

In the case with missing values, let $\cM := \{ 1,\dots,n\} \setminus  \{ t_j: j=1,\dots,\nu\} $ denote the time index set of the missing values with cardinality $|\cM| = m$. Then, we can write
\eqn
 \sum_{j=1}^\nu \bx_{t_j}(\om) \bx_{t_j}^T(\om) 
=  \sum_{t=1}^n \bx_t(\om) \bx_t^T(\om) 
-  \sum_{t \in \cM} \bx_t(\om) \bx_t^T(\om).
\label{e1}
\eqqn
Because the elements in $\bx_t(\om)$ are bounded in absolute value by 1 for all $t$ and $\om$,
we can write
\eq
n^{-1} \sum_{t \in \cM} \bx_t(\om) \bx_t^T(\om)
= O(m/n).
\eqq
Combining this expression with (\ref{e1}) and (\ref{D}) gives
\eqn
n^{-1} \sum_{j=1}^\nu \bx_{t_j}(\om) \bx_{t_j}^T(\om)  = \bD + O(n^{-1}) + O(m/n).
\label{D2}
\eqqn
Similarly, owing to (\ref{e}), we can write
\eqn
n^{-1} \sum_{j=1}^\nu \bx_{t_j}(\om) 
& = & n^{-1} \sum_{t=1}^n \bx_t(\om) 
- n^{-1} \sum_{t\in \cM} \bx_t(\om)   \notag \\
& = & \be + O(n^{-1}) +  O(m/n).
\label{e2}
\eqqn
Combining (\ref{D2}) and (\ref{e2}) with (\ref{bias0}) yields
\eq
\bmbeta_n(\om) & = & (\bD + o(1) + O(m/n))^{-1} ( \be+ O(n^{-1}) + O(m/n))  \mu  \notag \\
                           & =  & (\bD^{-1} \be+ O(n^{-1})+O(m/n) )\mu \notag \\
                           & = & (\be + O(n^{-1})+ O(m/n)) \mu.  
\eqq
Therefore, the left-hand side of (\ref{ls}) takes the form
\eqn
\sqrt{n} ( \hat{\bmbeta}_n(\om)  - \bmbeta_n(\om))
= \sqrt{n} ( \hat{\bmbeta}_n(\om)  - \bmbeta_0) + O(1/\sqrt{n}) + O(m/\sqrt{n}).
\label{bias2}
\eqqn
Finally, because $y_t = O_P(1)$ uniformly in $t$, we can write
\eq
n^{-1/2}  \sum_{j=1}^\nu  \bx_{t_j}(\om) (y_{t_j} -\mu)
& = & n^{-1/2}  \sum_{t=1}^n \bx_t(\om) (y_t -\mu) - n^{-1/2} \sum_{t \in \cM} \bx_t(\om)   (y_t -\mu)\\
& = & n^{-1/2}  \sum_{t=1}^n \bx_t(\om) (y_t -\mu)  - O_P(m/\sqrt{n} ).
\eqq
Combining this result with (\ref{clt0}) leads to
\eqn
n^{-1/2}  \sum_{j=1}^\nu \bx_{t_j}(\om) (y_{t_j} -\mu) \dlim  N(\0,\bU(\om))
\label{clt2}
\eqqn
conditional on the location of missing values. Because the limiting distribution does not depend on 
the location of missing values, the result (\ref{clt2}) also holds unconditionally. 
Substituting   (\ref{D2}), (\ref{bias2}), and (\ref{clt2}) in (\ref{ls})  proves (\ref{clt1}). Therefore,
under the condition that $m$ is a constant or grows with $n$ at a slower pace than $\sqrt{n}$, i.e., under the condition (\ref{m}),
the effect of missing values on the asymptotic normality of the TLSR solution vanishes as $n \linfty$.

This analysis shows that the loss of orthogonality for the trigonometric regressor due to missing values introduces  nontrivial bias and correlation in the TLSR solution and is the main cause for the TLSR solution to deviate from having the distribution in (\ref{clt2}). This distribution is restored
when the effect of nonorthogonality becomes negligible as it does under the condition (\ref{m}).
In general, it can be said that the TLSR solution  remains competitive 
when the impact of bias and correlation induced by missing values  
is less significant than the impact of errors introduced by missing value imputation.

\subsection{Quantile Regression}

For the TQR problem (\ref{tqr2}) with missing values, define
\eqn
\bmzeta_n := n^{-1/2} \sum_{j=1}^\nu \{ \al-I(y_{t_j} \le Q(\al)) \} \, \bx_{t_j}(\om).
\label{zeta0}
\eqqn
Because $\rho_\al(y) = (1/2) |y|  + (\al-1/2) y$, an application of  Knight's identity (Knight 1998),
$|y-z| - |z| =  -z (1-2 I(y \le 0)) + 2 \int_0^z \phi(y,x) \, dx$, where  $\phi(y,x) := I(y\le x) - I(y \le 0)$,  gives
\eq
\rho_\al(y-z) - \rho_\al(y) = - z (\al-I(y \le 0)) + \int_0^z \phi(y,x) \, dx. 
\eqq
Therefore, we can write
\eqn
\sum_{j=1}^\nu \rho_\al(y_{t_j} - Q(\al) - n^{-1/2} \bx_{t_j}^T(\om)\bmdel)
- \sum_{j=1}^\nu \rho_\al(y_{t_j} -  Q(\al)  ) = - \bmdel^T \bmzeta_n + \sum_{j=1}^\nu \xi_{n,t_j}(\bmdel),
\label{xi0}
\eqqn
where
\eq
\xi_{n,t}(\bmdel) := \int_0^{n^{-1/2} \bx_t^T(\om)   \bmdel} \phi (y_t -  Q(\al) ,x) \, dx.
\eqq
Straightforward calculation shows that 
\eq
\int_0^z \phi(y,x) \, dx 
= \left\{ 
\begin{array}{ll}
 (z-y) I(0 \le y \le z) & \text{ if $z \ge 0$}, \\
 (y-z) I(z < y \le 0)  & \text{ if $z < 0$}. \\
 \end{array}
 \right.
\eqq
This implies that  $0 \le \int_0^z \phi(y,x) \, dx  \le |z|$ for all $y \in \bbR$. Therefore, we obtain
\eq
0  \le \xi_{n,t}(\bmdel) \le n^{-1/2} | \bx_t^T(\om) \bmdel|.
\eqq
As a result, 
for fixed $\bmdel \in \bbR^3$, we can write $\xi_{n,t}(\bmdel)  = O(n^{-1/2})$ uniformly in $t$. This implies that
\eqn
\sum_{j=1}^\nu \xi_{n,t_j}(\bmdel)
= \sum_{t=1}^n \xi_{n,t}(\bmdel)
- \sum_{t \in \cM} \xi_{n,t}(\bmdel)
= \sum_{t=1}^n \xi_{n,t}(\bmdel) - O(m/\sqrt{n}).
\label{xi2}
\eqqn
Moreover, let $\bD_n := n^{-1} \sum_{t=1}^n \bx_t^T(\om) \bx_t(\om)$. Under the condition that $F(\cdot)$ is sufficiently smooth in the vicinity of $Q(\al)$ and that $\{ y_t \}$ has sufficiently weak serial dependence  (Li 2008; 2012), it can be shown  that
\eqn
 \sum_{t=1}^n \xi_{n,t}(\bmdel)
 = (1/2)  \dot{F}(Q(\al)) \bmdel^T \bD_n \bmdel + o_P(1)
 \label{xi}
\eqqn
for any fixed $\bmdel \in \bbR^3$. 
Under the condition (\ref{m}), combining (\ref{xi}) with  (\ref{xi0}) and (\ref{xi2}) yields
\eqn
\lefteqn{
\sum_{j=1}^\nu \rho_\al(y_{t_j} - Q(\al) - n^{-1/2} \bx_{t_j}^T(\om) \bmdel)
- \sum_{j=1}^\nu \rho_\al(y_{t_j} -  Q(\al)  )} \notag \\
& = & - \bmdel^T \bmzeta_n + (1/2)  \dot{F}(Q(\al)) \bmdel^T \bD_n \bmdel + o_P(1)
\label{sum}
\eqqn
for any fixed $\bmdel \in \bbR^3$. This result can be strengthened by the Convexity Lemma in Pollard (1991) to hold uniformly in $\bmdel \in \Del$ for any compact set $\Del \subset \bbR^3$. 

Note that $Q(\al) + n^{-1/2} \bx_{t_j}(\om) \bmdel = \bx_{t_j}^T(\om) ( \bmbeta_0(\al) + n^{-1/2} \bmdel)$. Therefore, as a function of $\bmdel := \sqrt{n} (\bmbeta - \bmbeta_0(\al))$,  the left-hand side of (\ref{sum}) is minimized by $\hat{\bmdel}_n := \sqrt{n} (\hat{\bmbeta}_n(\om,\al) - \bmbeta_0(\al))$ with 
$\hat{\bmbeta}_n(\om,\al)$ given by (\ref{tqr2}). The leading term on the right-hand side
of (\ref{sum}) is a  quadratic function of $\bmdel$ which is minimized by $\tilde{\bmdel}_n := (1/\dot{F}(Q(\al))) \bD_n^{-1} \bmzeta_n = \dot{Q}(\al) \bD_n^{-1} \bmzeta_n$. We can show that $\hat{\bmdel}_n = \tilde{\bmdel}_n + o_P(1)$  by combining (\ref{sum}) with an argument similar to the last part of the proof of Theorem 1 in Pollard (1991). This result implies that
\eqn
\sqrt{n} (\hat{\bmbeta}_n(\om,\al) - \bmbeta_0(\al)) = \dot{Q}(\al) \bD_n^{-1} \bmzeta_n +o_P(1).
\label{bah}
\eqqn
Finally, observe that 
\eqn
\bmzeta_n = n^{-1/2} \sum_{t=1}^n \{ \al-I(y_{t} \le Q(\al))\} \, \bx_{t}(\om) + O_P(m/\sqrt{n}).
\label{zeta}
\eqqn
Under the condition that $\{ y_t \}$ has sufficiently weak serial dependence (Li 2012; 2025), 
we have
\eq
n^{-1/2} \sum_{t=1}^n \{ \al-I(y_{t} \le Q(\al)) \} \, \bx_{t}(\om) 
\dlim 
N(\0,\bLam(\om,\al)),
\eqq
where
\eq
\bLam(\om,\al) := \al(1-\al) \diag\{1, h(\om,\al)/2,h(\om.\al)/2\}.
\eqq
Combining this result with (\ref{D2}), (\ref{bah}), and (\ref{zeta})  leads to  (\ref{clt}) under the condition (\ref{m})
upon noting that $\bV(\om,\al) = \dot{Q}^2(\al) \bD^{-1} \bLam(\om,\al) \bD^{-1}$. 

In conclusion, under the condition  (\ref{m}) which is satisfied when  $m$ is a constant or grows with $n$ at a slower pace than $\sqrt{n}$,  the effect of missing values on the asymptotic normality (\ref{clt})for the TQR soluiton  diminishes as $n \linfty$. This asymptotic distribution becomes invalid when the presence of missing values destroys the orthogonality of the trigonometric regressor, as in the case of TLSR. But the TQR 
solution  can be competitive when the impact of missing values  
is less significant than the impact of  imputation errors.

\subsection{Alternative Scaling}

While the QDFT can be calculated according to  (\ref{qdft}) using the normal scaling factor $n$, 
which is the length of the complete  time series $n$, we consider an alternative method 
by replacing $n$ with the number of nonmissing values $\nu$.  
This method is motivated by the fact that the central limit theorem, which determines the asymptotic 
distribution of the TQR coefficients, is directly related to a sum over $\nu$ nonmissing values, as shown in (\ref{zeta0}), which prefers the scaling factor $\nu^{-1/2}$ over $n^{-1/2}$ for finite sample sizes.

To be consistent with the alternative scaling method for the QDFT,  
the quantile periodogram in (\ref{qper2}) should also be calculated from the resulting QDFT by using 
the scaling factor $\nu^{-1}$ instead of $n^{-1}$. The QSER remains to be calculated by (\ref{qser}) with no change
because it is, by definition, the inverse Fourier transform of the QDFT as an $n$-point sequence.

\section{Simulation Study}

In this section, we present the results of a simulation study 
using a set of simulated time series with $d=2$. This data sets without missing values has been 
employed in Li (2026a; 2026b). Additional results can be found in Appendix I. 
We consider the situation where missing values of a fixed percentage occur in the time series 
at random locations that are statistically independent of the values of the time series.

\begin{figure}[p]
\centering
\includegraphics[height=6in,angle=-90]{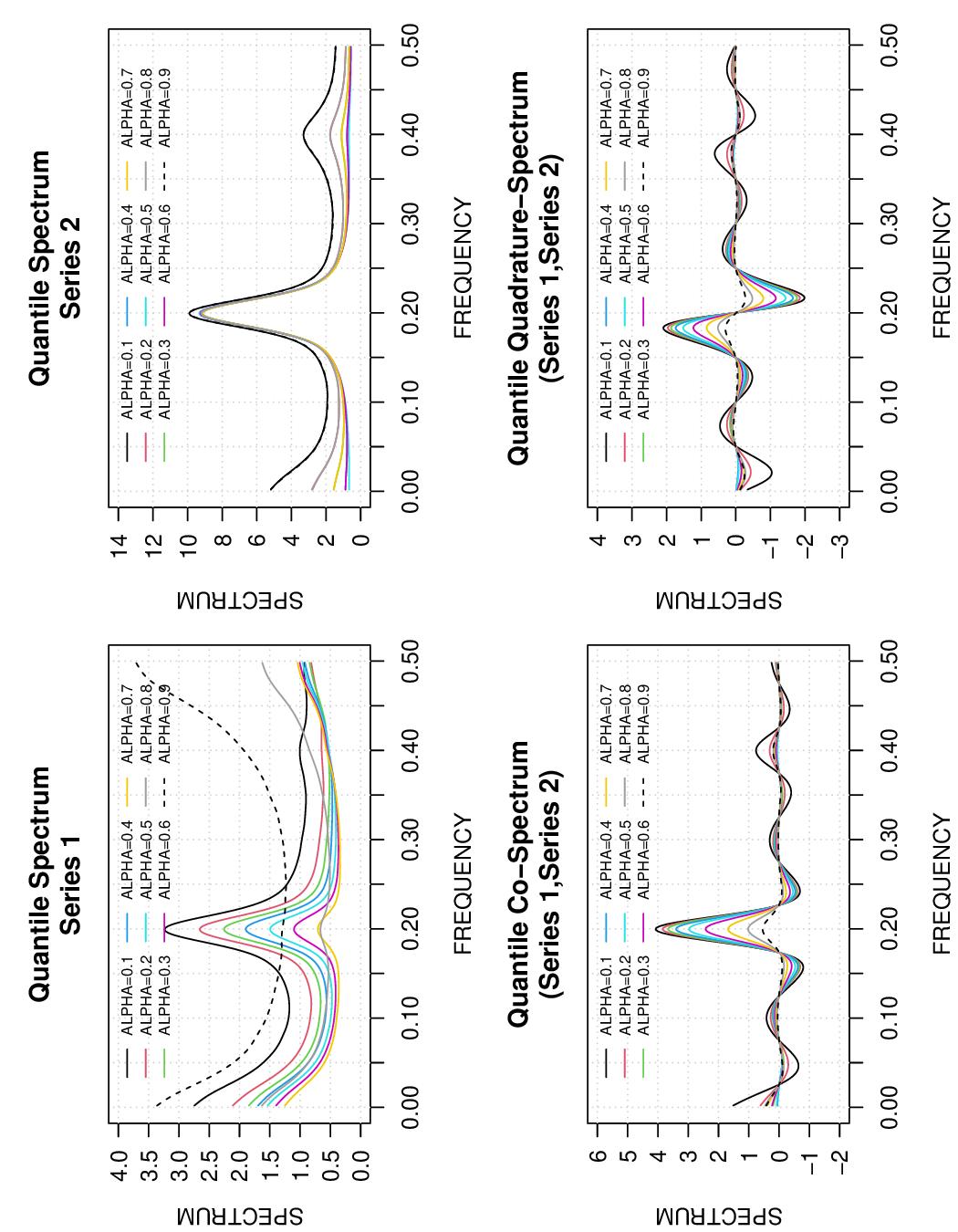}
\caption{Quantile spectrum defined by (\ref{qspec}) for the  process (\ref{y}) as function 
of  $f := \om/(2\pi)$ at  quantile level $\al= 0.1,0.2,\dots,0.9$.
First row, $q_{11}(\om,\al)$ and  $q_{22}(\om,\al)$.
Second row, the real part and the imaginary part of $q_{12}(\om,\al)$.}
\label{fig:qspec}
\end{figure}

\begin{figure}[p]
\centering
\includegraphics[height=6in,angle=-90]{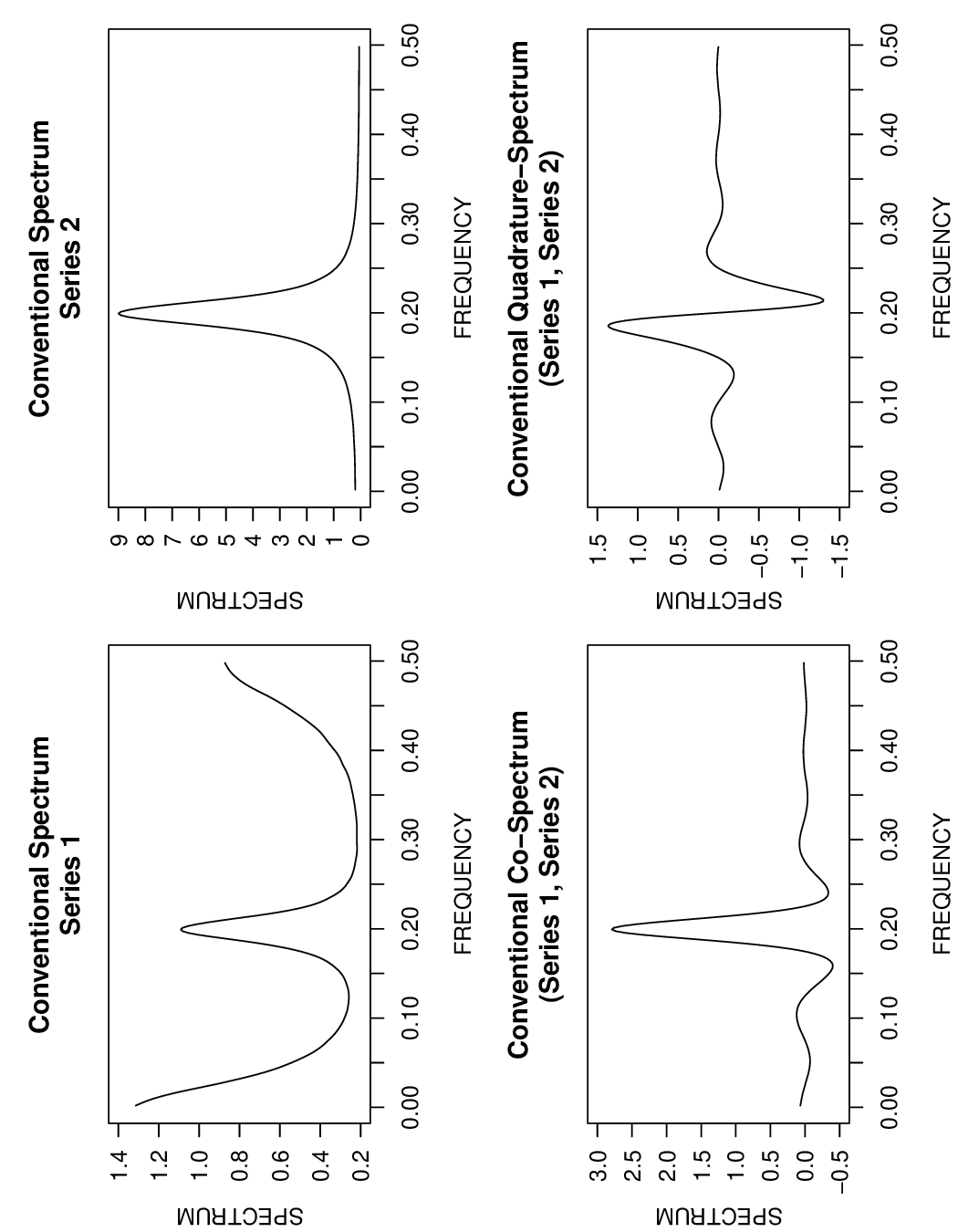}
\caption{Conventional spectrum of the process (\ref{y}) as function 
of  $f := \om/(2\pi)$, arranged in the same way as Figure~\ref{fig:qspec}. }
\label{fig:spec}
\end{figure}

\begin{figure}[t]
\centering
\includegraphics[height=6.25in,angle=-90]{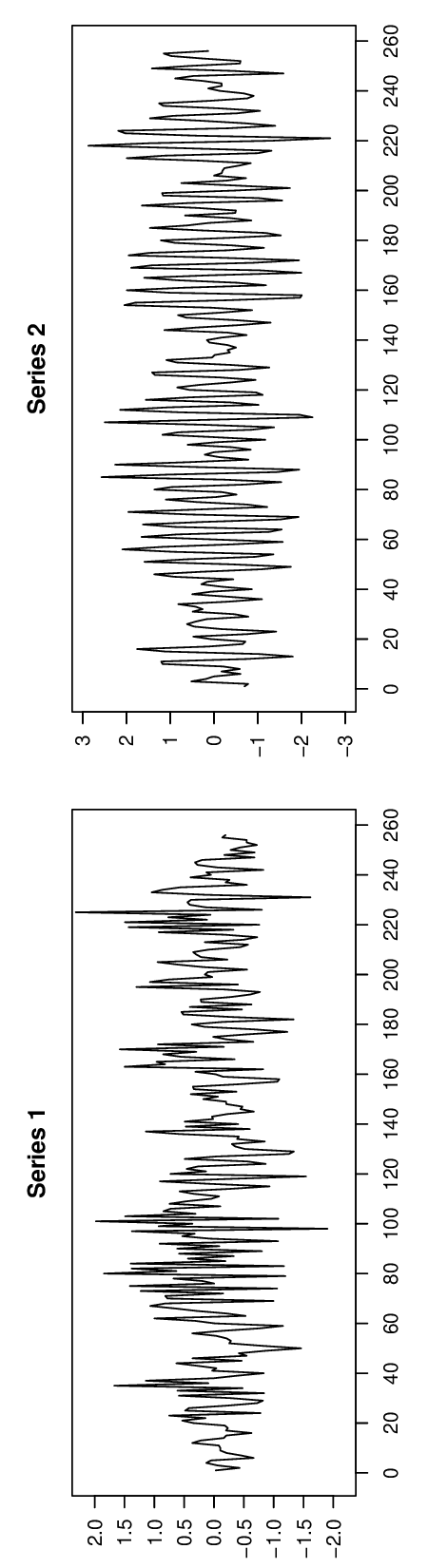}
\vspace{-0.1in}
\caption{An example of time series generated by (\ref{y}) with $n=256$.}
\label{fig:tsplot}
\end{figure}

Let $\{ \xi_{1,t} \}$, $\{ \xi_{2,t} \}$, and $\{ \xi_{3,t} \}$ be 
zero-mean and unit-variance AR series satisfying $\xi_{1,t} =  0.8 \, \xi_{1,t-1} + \ep_{1,t}$,
$\xi_{2,t} =  -0.7 \, \xi_{2,t-1} + \ep_{2,t}$, and $\xi_{3,t} =  2 r \cos(2\pi f_0) \, \xi_{3,t-1} - r^2\, \xi_{3,t-2} + \ep_{3,t}$ with $r=0.9$ and $f_0 =0.2$, where $\{\ep_{1,t} \}$, $\{\ep_{2,t} \}$, 
and  $\{\ep_{3,t} \}$  are mutually independent Gaussian white noise. 
The conventional spectra of these processes exhibit lowpass, highpass, 
and bandpass (around frequency $f_0$) characteristics, respectively. Let $\{ z_{t} \}$ be a nonlinear mixture
of $\{ \xi_{1,t} \}$ and $\{ \xi_{2,t} \}$ defined by $z_{t}   :=  \phi_1(\xi_{1,t}) \, \xi_{1,t}+ (1-\phi_1(\xi_{1,t})) \, \xi_{2,t}$, where $\phi_1(y) := 0.9 I(y < -0.8) + 0.2  I(y > 0.8) + \{ 0.9 - (7/16) (y + 0.8)\} I(|y| \le 0.8)$.
Because $\phi_1(y)$ equals 0.9 for $y < -0.8$ and 0.2 for $y > 0.8$, the series
$\{ z_t \}$ behaves very similarly to $\{ \xi_{1,t} \}$ at lower quantiles and somewhat  similarly 
to $\{ \xi_{2,t} \}$ at higher quantiles. The final series $\by_t := [y_{1,t}, y_{2,t}]^T$   is given by
\eqn
 \left\{
\begin{array}{l}
y_{1,t}  :=  \phi_2(z_{t}) \, z_{t} + (1-\phi_2(z_{t})) \, \xi_{3,t}, \\
y_{2.t}  :=  \xi_{3,t+10},
\end{array} \right.
\label{y}
\eqqn
where $\phi_2(y) := 0.5 I(y <  -0.4) +  I(y > 0.4) + \{ 0.5 + (5/8) (y + 0.4)\} I(|y| \le 0.4)$.
Figure~\ref{fig:qspec} depicts the quantile spectrum of this process at selected quantile levels.
Figure~\ref{fig:spec} depicts the conventional spectrum of this process.
Figure~\ref{fig:tsplot}  shows a realization of this process with $n=256$.

To evaluate the impact of missing values on TQR for finite sample size,  we consider the problem of 
estimating the quantile spectrum (\ref{qspec}) by the TQR-based 
AR estimator  (\ref{sar}) for fixed $\al$. The accuracy of spectral estimation is measured by the Kullback-Leibler 
spectral divergence defined by
\eq
{\rm KLD}(\al) := 
\frac{1}{|\Omega|}
\sum_{\om \in \Omega} \bigg\{ \tr \big( \hat{\bS}(\om,\al) \, \bS^{-1}(\om,\al) \big)
- \log \frac{| \hat{\bS}(\om,\al)| }{ |\bS(\om,\al)| } - d \bigg\}.
\eqq
where  $\Om := \Om_n \cap (0,\pi)$ is the set of Fourier frequencies in $(0,\pi)$. The KLD is a nonnegative quantity that equals zero when $\hat{\bS}(\om,\al) = \bS(\om,\al)$
for all $\om \in \Omega$. This quantity is related to Whittle's likelihood which has been used for time series modeling (Whittle 1953). It has also been used to measure dissimilarity between conventional spectra for  time series clustering and classification (Kakizawa et al.\ 1998).  Given multiple quantile levels 
$\{ \al_\ell: \ell=1,\dots,L \}$, we measure the overall ensemble accuracy of the AR estimator 
by the mean KLD defined as $E\{ L^{-1} \sum_{\ell=1}^L {\rm KLD}(\al_\ell)\}$ based on Monte Carlo simulation.

\begin{table}[t]
\vspace{0.0in}
{\footnotesize
\begin{center} 
\caption{Mean KLD  of the AR Estimator for the Process  (\ref{y})}
\label{tab:err}
\begin{tabular}{c|c|cccc|ccccccc} \toprule
    &     &  \multicolumn{4}{c|}{5\% Missing}  & \multicolumn{4}{c}{10\% Missing}    \\  
 $n$ &  Complete & (a) & (b) & (c) & (d) & \multicolumn{1}{c}{(a)}  & \multicolumn{1}{c}{(b)} & (c) & (d) \\ \midrule
  256  &  0.3135   & 0.3259 & 0.3202 & 0.3225  & 0.3336 & 0.3580  & 0.3293  & 0.3414 & 0.4121 \\ 
  512 &  0.1814  & 0.1865   & 0.1852 &  0.1875 & 0.2122 & 0.2059   & 0.1930 & 0.2063 & 0.3431 \\
\hline
\end{tabular} 
\end{center}
}
{\scriptsize 
\begin{center}
\begin{minipage}{5in}
Results are based on 1000 Monte Carlo runs. AR order is selected by AIC.
(a) TQR coefficients are scaled by $n$. (b) TQR coefficients are scaled by $\nu$. (c) Missing values are imputed by exponentially weighted moving averages. (d) Missing values are imputed by predicted values from ARMA-based Kalman filter.
\end{minipage}
\end{center}
}
\end{table}

Table~\ref{tab:err} contains the mean KLD of the AR estimator at quantile levels 
$\{ \al_\ell \} = \{0.1,0.2,\dots,0.9\}$ for the process (\ref{y}) with two percentages
 of missing values ($m/n=5\%$ and $10\%$) and two sample sizes $(n=256$ and $512$).
 The results are based on 1000 Monte Carlo runs.   In each Monte Carlo run, the order $p$ of the AR estimator is automatically selected by minimizing the average AIC over $\{ \al_\ell \}$. For reference,
Table~\ref{tab:err} also contains the corresponding results obtained from the complete data. 
We consider the alternative scaling by $\nu$ in the calculation of QDFT  as well as the normal scaling by $n$.  The results in Table~\ref{tab:err} show that the alternative scaling method is quite effective in reducing the impact of missing values on the accuracy of the AR estimator, especially for the case of higher percentage of missing values.

For comparison, Table~\ref{tab:err} contains the results obtained when the missing values are imputed by 
the exponentially weighted moving averages and by the predictions of a Kalman filter in the smoothing mode.
The imputation is done by using the R functions {\tt na\underline{ }ma()} and {\tt na\underline{ }Kalman()} from the package `imputeTS' (Moritz 2026). The former employs a moving average model with fixed weights. The latter is based on a stationary nonseasonal ARMA model fitted to the nonmissing values by the R function {\tt auto.arima()} from the package `forecast' (Hyndman 2026). The results show 
that the Kalman filter method does not work as well as the moving average method in this example 
despite a more complicated model and a long computer time. A closer examination reveals that the inferior performance of the Kalman filter  is mainly caused by the function {\tt na\underline{ }Kalman()} producing zeros as imputed values  in many realizations of the first  series $\{ y_{1,t}\}$, which gives rise to poor AR estimates at certain quantiles such as $\al =0.5$. The mismatch of  a linear ARMA model to the nonlinear mixture series seems largely responsible for this failure. (See Appendix I for an example where the Kalman filter works better when the ARMA model matches the data-generating process.) Such modeling problems are totally avoided when employing the imputation-free TQR method with the alternative scaling. It outperforms both imputation methods in the mean KLD.

\begin{figure}[t]
\centering
\includegraphics[height=6in,angle=-90]{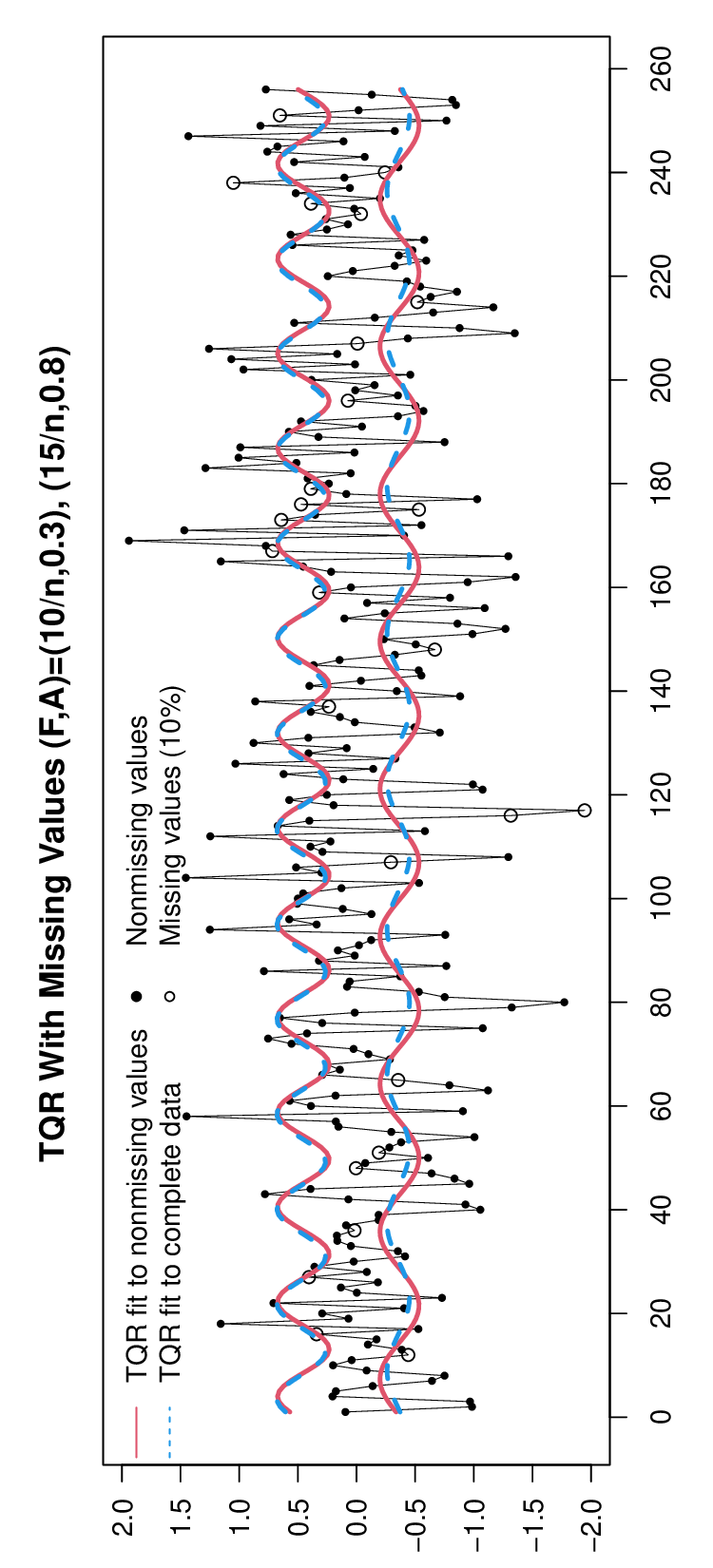} 
\vspace{-0.1in}
\caption{TQR fit at  $(\om,\al) = (2\pi \times 10/n,0.3), (2\pi \times 15/n,0.8)$ for a time series of length $n=256 $ generated according to the first equation in  (\ref{y}). Solid point, nonmissing values. Open circle, 
missing values $(m/n=10\%$). Thick solid line, TQR fit to nonmissing data. Thick dashed line, TQR fit to complete data.}
\label{fig:ts}
\end{figure}

For a time series generated by the first equation in (\ref{y}), Figure~\ref{fig:ts} compares the TQR fit $\{\bx_t^T(\om) \hat{\bmbeta}_n(\om,\al): t=1,\dots,n\}$ when the 10\% missing values (open circles) are removed to the corresponding TQR fit obtained with the complete data.  Visual inspection finds a difference between the two versions of the TQR fit, but the impact of removing the  missing values  is relatively small in comparison with the magnitude of the fit. This error can be smaller than that produced by an imputation method with ill-fitted models.

\begin{figure}[p]
\centering
\includegraphics[height=6in,angle=-90]{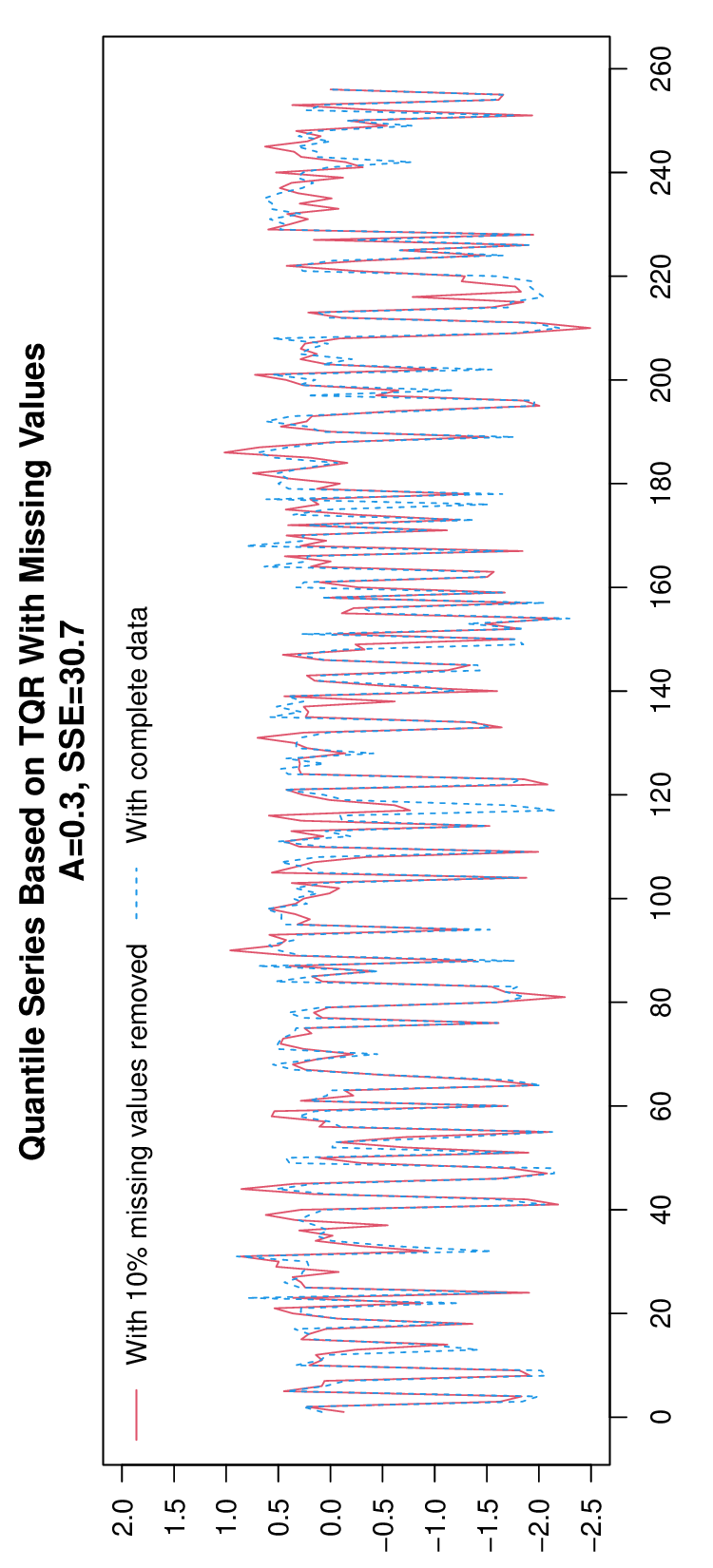} \\
(a) \\
\includegraphics[height=6in,angle=-90]{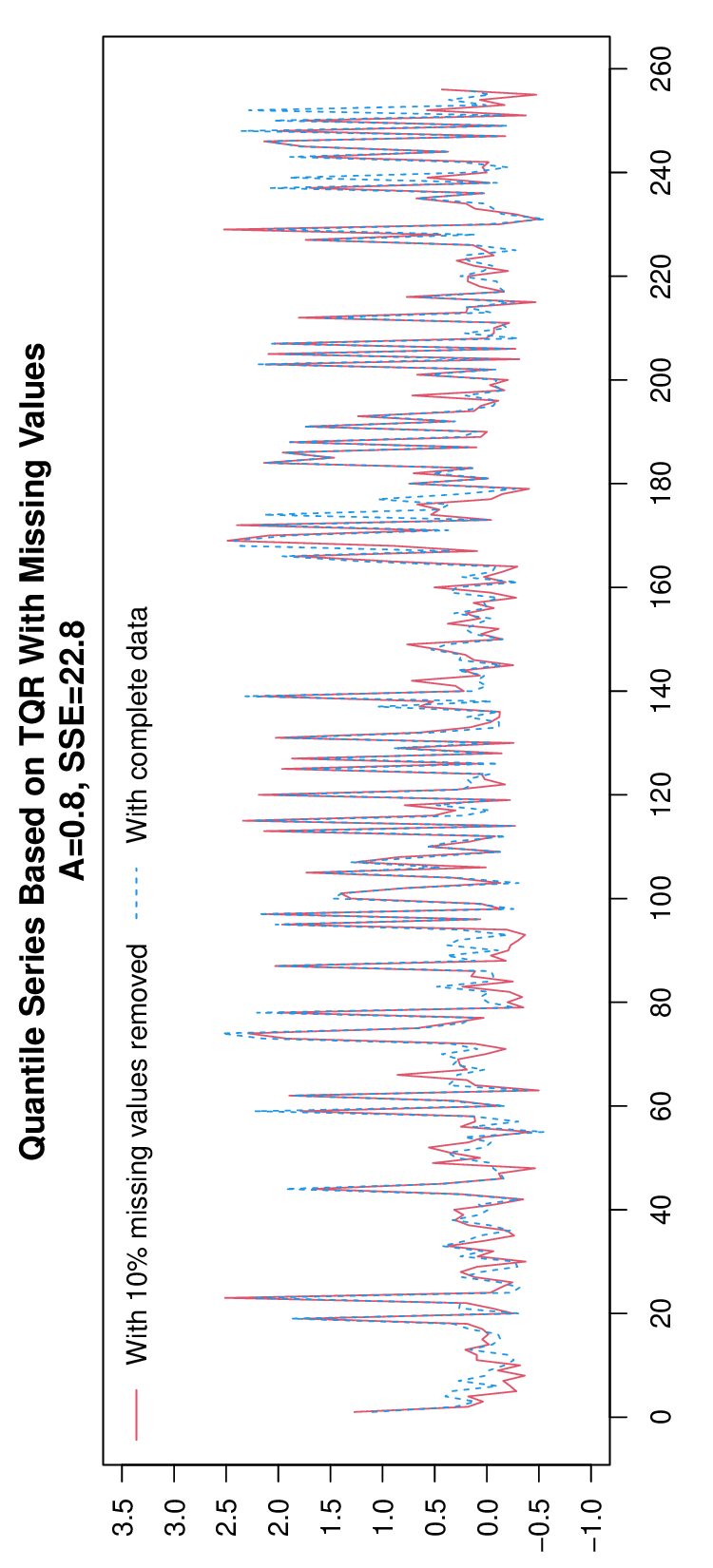} \\
(b) \\
\caption{QSER  of the time series shown in Figure~\ref{fig:ts} at (a) $\al = 0.3$ and (b) $\al=0.8$.
Solid line, QSER basd on TQR with missing values removed. Dashed line, QSER based on TQR using complete data. 
In the case of missing valuee, the QSER is derived from the QDFT  scaled by the number of nonmissing values $\nu$. }
\label{fig:qser}
\end{figure}

For the same time series, Figure~\ref{fig:qser} further compares the QSER defined by (\ref{qser}) based on 
 the TQR when missing values removed with that obtained from complete data. In the case of missing values, the QDFT in (\ref{qdft})  is scaled by $\nu$ instead of $n$. The resulting sum of squared error (SSE) equals 30.7 for $\al = 0.3$ and 22.8 for $\al=0.8$. This result compares favorably with the SSE obtained when the QDFT is scaled by $n$, i.e., 33.7 and  26.1, respectively. The smaller SSE is directly responsible for the improved accuracy in the AR estimator shown in column (b) of Table~\ref{tab:err} over that in column (a).

\section{Analysis of Financial Time Series}

\begin{figure}[p]
\centering
\includegraphics[height=3.2in,angle=-90]{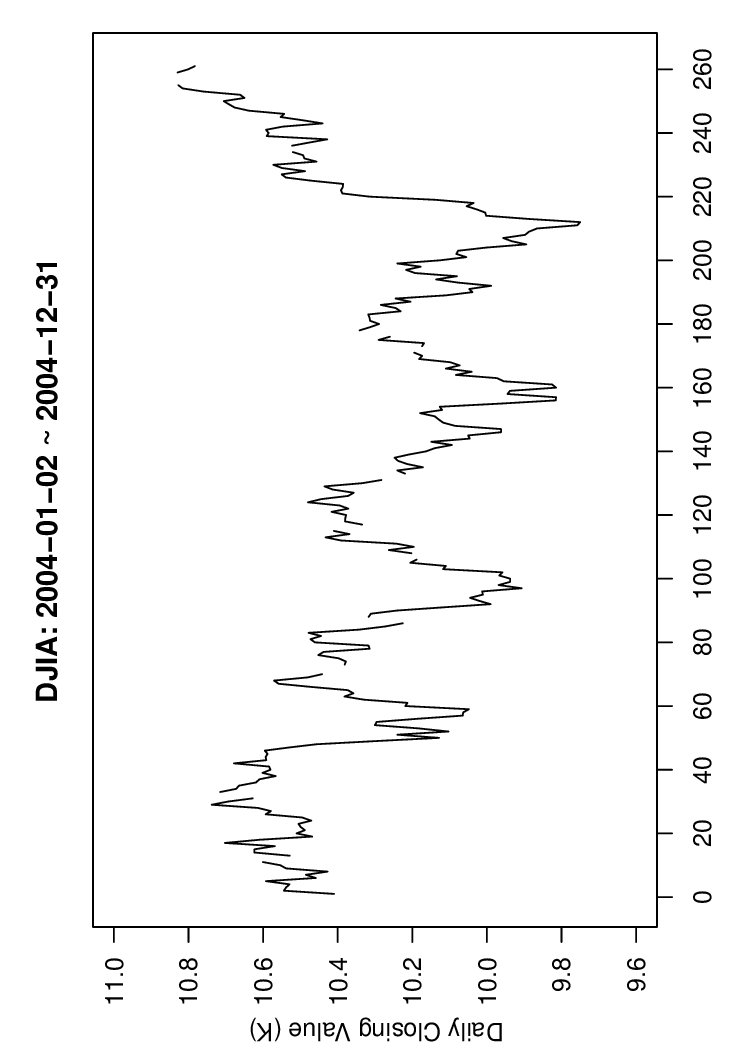} 
\includegraphics[height=3.2in,angle=-90]{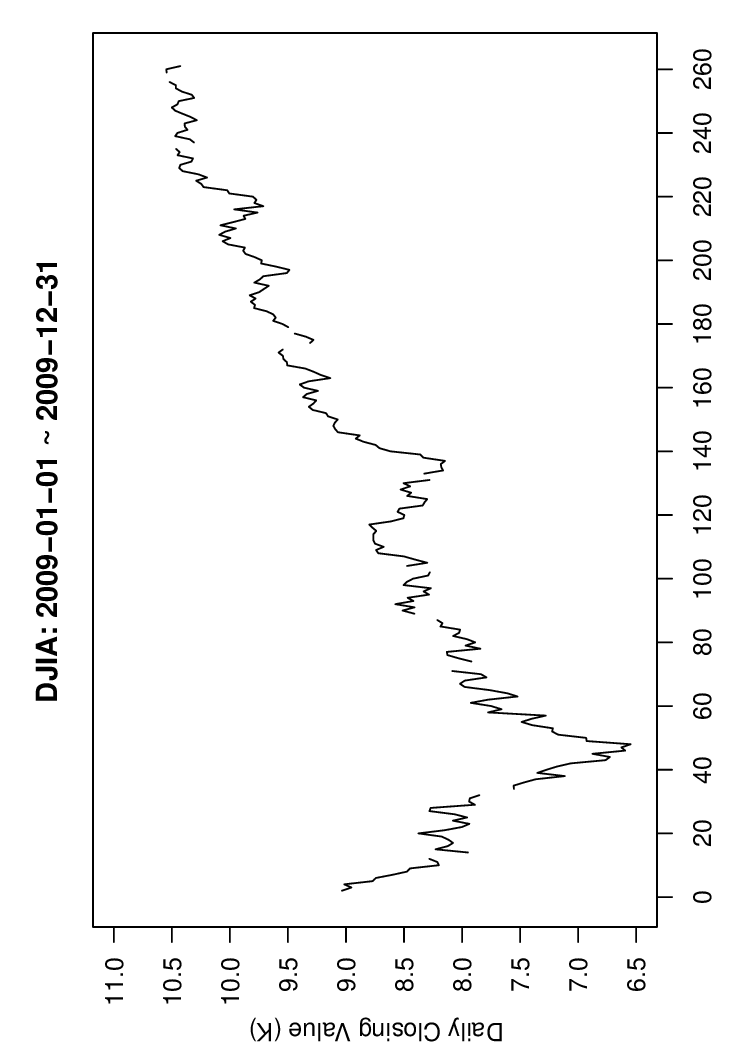} \\
\centering{(a) \hspace{3.25in}(b) }\\
\caption{Daily closing values of DJIA on 261 weekdays in the period of (a) 2004-01-02 to 2004-12-31 and 
(b) 2009-01-01 to 2009-12-31.  Gaps indicate missing values on holidays.}
\label{fig:djia1}
\vspace{0.2in}
\includegraphics[height=3.2in,angle=-90]{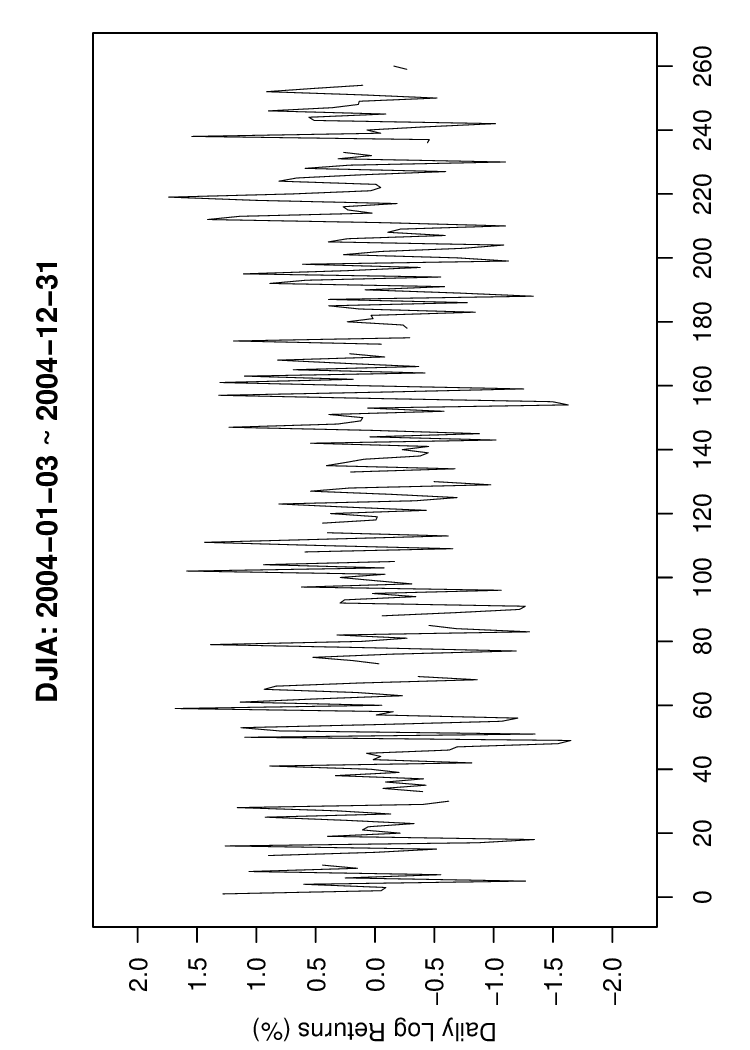} 
\includegraphics[height=3.2in,angle=-90]{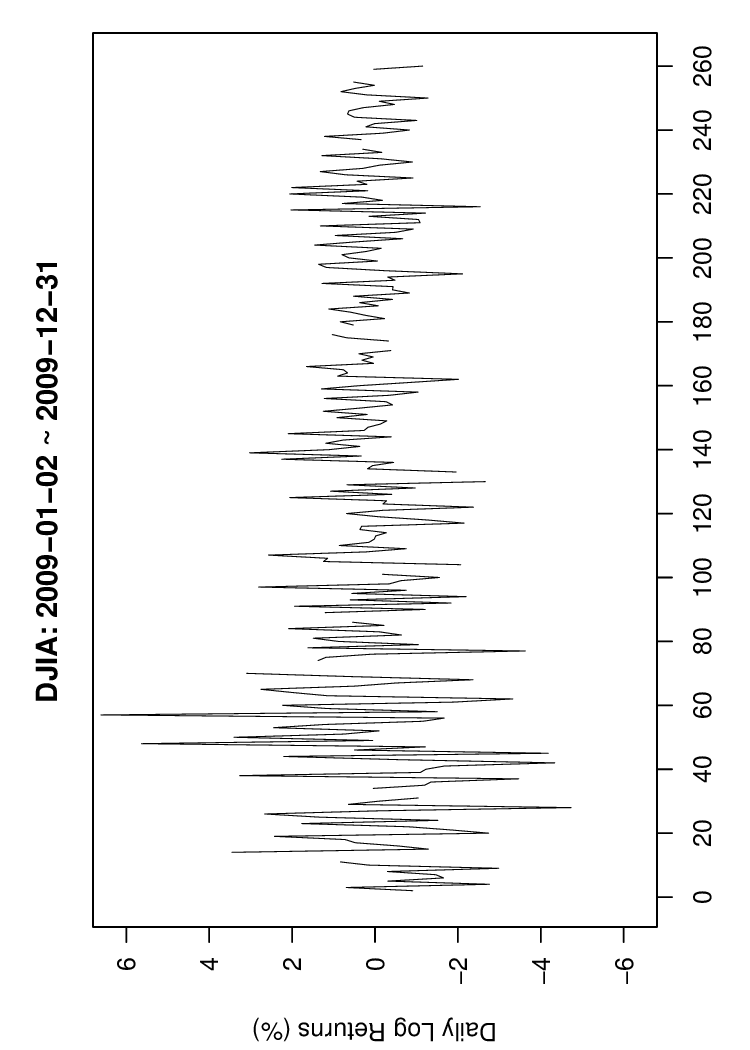} \\
\centering{(a) \hspace{3.25in}(b) }\\
\caption{Daily log returns of DJIA on 260 weekdays in the period of (a) 2004-01-03 to 2004-12-31 and 
(b) 2009-01-02 to 2009-12-31.  Gaps indicate missing values due to holidays. }
\label{fig:djia2}
\end{figure}

Because financial markets are closed on holidays, daily closing values of the Dow Jones Industrial 
Average (DJIA) index shown in Figure~\ref{fig:djia1} contain a number of gaps when treated as a time series by the calendar weekdays  (excluding Saturdays and Sundays).
The TQR method can be used to perform calendar-based cycle analysis  for such time series without 
resorting to missing value imputation.

To that end, we employ the daily log returns defined by $y_t := \log(p_t/p_{t-1})$, where $p_t$ denotes
the closing value in day $t$. Note that for a given day $t$, the value $y_t$ is considered missing when $p_t$ or $p_{t-1}$ is missing. Therefore, one isolated missing value in the series $\{ p_t\}$ results in two consecutive missing values in the series $\{ y_t\}$, and two consecutive missing values in $\{ p_t \}$ gives 
three consecutive missing values in $\{ y_t \}$. We consider the two series shown in Figure~\ref{fig:djia1} which comprise 261 closing values of DJIA (including 13 missing values) on the weekdays of year 2004 (between 2004-01-02 and 2004-12-31) and  year 2009 (between 2009-01-01 and 2009-21-31), respectively. 
Figure~\ref{fig:djia2} depicts the corresponding series $\{ y_t \}$ of length $n=260$, comprising log returns  
on the weekdays of year 2004 (between 2004-01-03 and 2004-12-31) and year 2009 (between 2009-01-02 and 2009-21-31), respectively, each having 23 missing values.

According to Hurst's cycle theory (Hurst 1970), the movement of financial market 
prices is the result of certain combination of harmonically related cycles. 
In this study, we focus on Hurst's nominal cycles of 40 and 20 weeks as well as 
the harmonically related 10-week cycle. To detect these cycles using TQR, we set $\om = 2 \pi \times 1.25/n$, 
$2\pi \times 2.5/n$, and $2\pi \times 5/n$, respectively. The first frequency generates 1.25 cycles over 260 
weekdays (or 52 weeks), So the exact periodicity of the 40-week cycle is $52/1.25 = 41.6$ 
weeks. Similarly, the exact periodicity of the 20-week cycle and the 10-week cycle is $52/2.5 = 20.8$ weeks and 
$52/5 = 10.4$ weeks, respectively.
In addition, we also consider the 52-week (yearly) cycle and the harmonically related 26-week (half-year) cycle 
by setting  $\om = 2\pi \times 1/n$ and $2\pi \times 2/n$, respectively. For each frequency, we compute the TQR-based quantile periodogram $Q_n(\om,\al)$ according to (\ref{qper2}) at quantile levels $\al=0.1,0.2,\dots,0.9$  
in order to explore the cyclical behavior across the distribution of $\{ y_t \}$.

\begin{table}[t]
\vspace{0.0in}
{\footnotesize
\begin{center} 
\caption{Boostrap-Based $p$-Values for Cycle Detection in DJIA}
\label{tab:DJIA}
\begin{tabular}{c|ccccc|cccccc} \toprule
    &     \multicolumn{5}{c|}{2004-01-03 to 2004-12-31}  & \multicolumn{5}{c}{2009-01-02 to 2009-12-31}    \\  
 $\al$ &  10-Week & 20-Week & 40-Week & 26-Week & 52-Week & 10-Week & 20-Week & 40-Week & 26-Week & 52-Week \\ \midrule
  0.1  &  0.2726 & {\bf 0.0140} & 0.7890 & 0.1494 &  0.7304  & 0.6944 & 0.8140  & {\bf 0.0160} & 0.6410  & {\bf 0.0008}  \\ 
  0.2 &  0.0886  & 0.3280   & 0.9910 & 0.2820 &  0.6670 & 0.7934 & 0.1286   & 0.0726 & 0.6126 & {\bf 0.0042}  \\
  0.3 &  0.1022  & 0.9614   & 0.7808 &  0.3132 & 0.5836 & 0.4272 & 0.2254   & {\bf 0.0318} & 0.4778 & {\bf 0.0020}  \\
  0.4 &  {\bf 0.0048}  & 0.6706   & 0.6876 &  0.4286 & 0.6342 & 0.7016 & 0.2892   & 0.7706 & 0.6894  & 0.0180  \\
  0.5 &  0.0562  & 0.6952   & 0.6722 & 0.2860 &  0.4628 & 0.8066 & 0.0768   & 0.8120 & 0.6672 & 0.3470  \\
  0.6 &  0.1742  & 0.4480   & 0.3166 & 0.2408 & 0.2864 & 0.9420 & 0.1500   & 0.6420 &  0.2032 & 0.6224 \\
  0.7 &  {\bf 0.0216}  & 0.3414   & 0.9356 & 0.5218 & 0.8866 & 0.7524 & 0.1552    & 0.4266 & {\bf 0.0488} & 0.2300 \\
  0.8 &  {\bf 0.0034}  & 0.8976   & 0.7838 & 0.7364 & 0.7972 & 0.9804 & 0.1904   & 0.2970 & 0.1570 & 0.1498  \\
  0.9 &  {\bf 0.0036}  & 0.5910   & 0.5684 & 0.8254 & 0.7130 & 0.6994 & 0.5314   & {\bf 0.0486} & {\bf 0.0214} & {\bf 0.0070}  \\
\hline
\end{tabular} 
\end{center}
}
{\scriptsize 
\begin{center}
\begin{minipage}{6in}
Results are based on 5000 bootstrap series generated by sampling the original series of daily
log returns without replacement. Bold-face font highlights the $p$-values that are less than 0.05.
\end{minipage}
\end{center}
}
\end{table}

To detect the presence of a cycle at a given quantile, we compare the computed value of the quantile periodogram 
$Q_n(\om,\al)$ with the corresponding values obtained from $B=5,000$ bootstrap series. Each bootstrap series 
is generated by randomly sampling the original series $\{ y_t \}$ without replacement.  
This bootstrapping procedure preserves the marginal distribution of the original series but breaks up any serial dependence including 
cyclical patterns. For fixed $\om$ and $\al$, the $p$-value  of the bootstrap test is defined as
\eq
\text{$p$-value} := B^{-1} \sum_{b=1}^B I\Big( Q_{n}^{(b)}(\om,\al) > Q_n(\om,\al) \Big), 
\eqq
where $Q_{n}^{(b)}(\om,\al)$ denotes the quantile periodogram obtained from a 
bootstrap sample of $\{ y_t:t=1,\dots,n \}$.  A sufficiently small $p$-value 
suggests the presence of a cyclical pattern, with periodicity $2\pi /\om/5$ weeks,
that oscillates around the $\al$-quantile of $\{ y_t \}$.
Table~\ref{tab:DJIA} contains the $p$-values of the bootstrap test for different cycles 
at different quantile levels in the year 2004 and the year 2009, respectively.

\begin{figure}[p]
\centering
\includegraphics[height=3.2in,angle=-90]{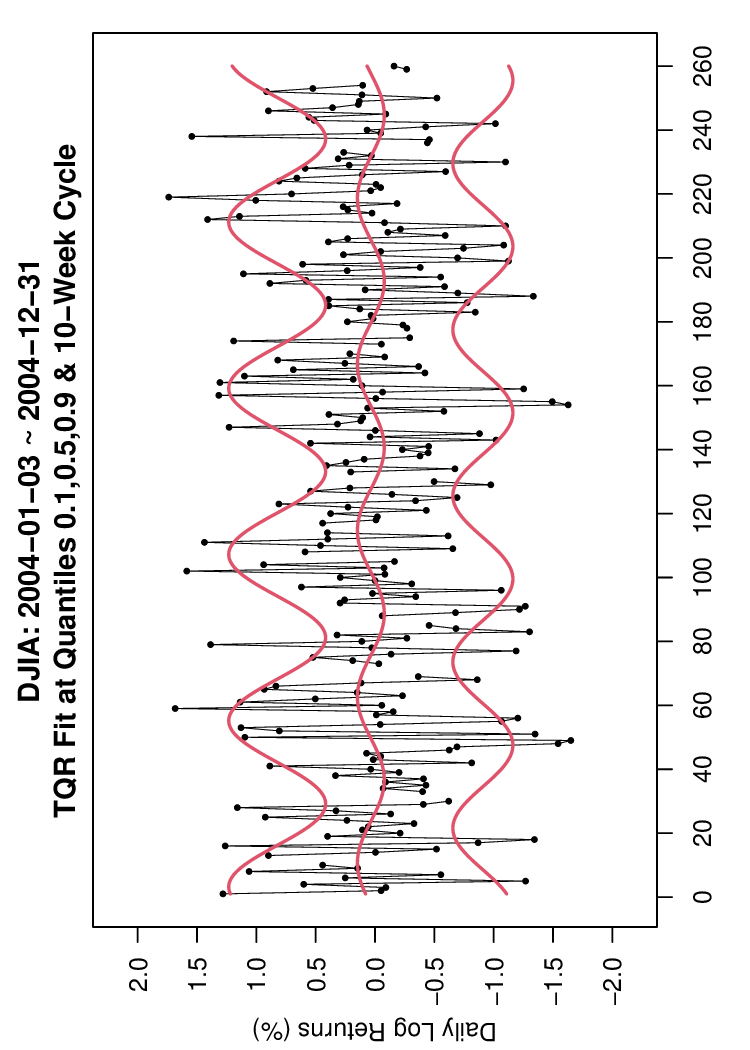} 
\includegraphics[height=3.2in,angle=-90]{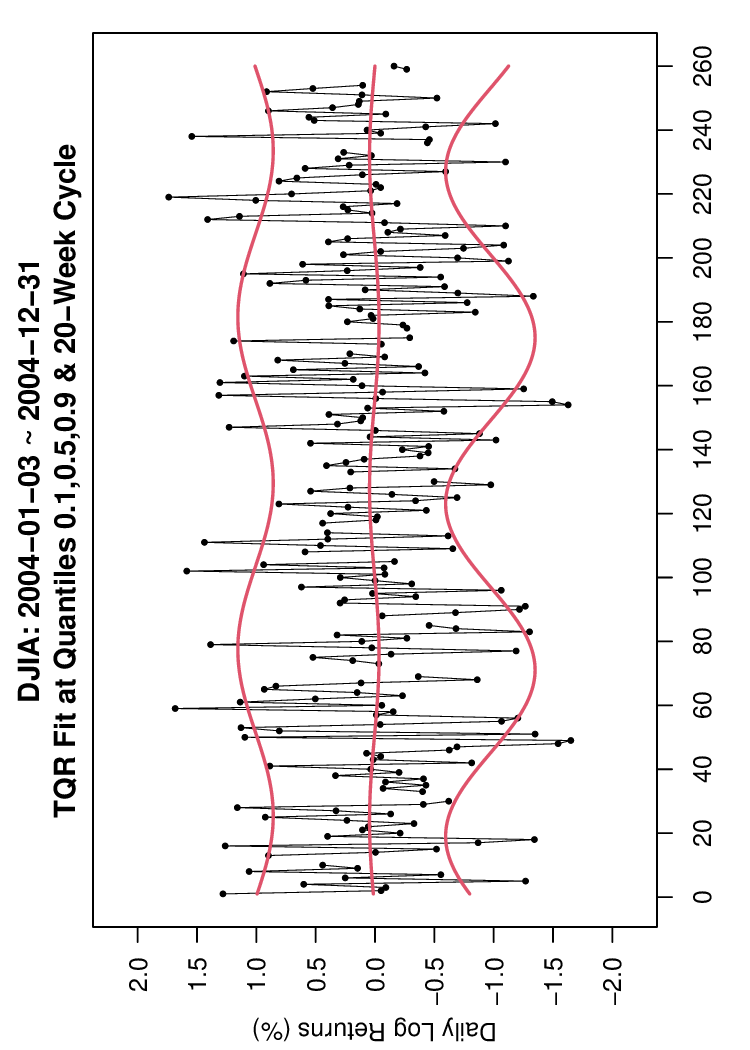} \\
\centering{(a) \hspace{3.25in}(b) }\\
\caption{Daily log returns of DJIA on 260 weekdays from 2004-01-03 to 2004-12-31
and the TQR fit at $\al =0.1,0.5,0.9$ with (a) $\om = 2 \pi \times 5/n$ (10-week cycle) and 
(b) $\om = 2 \pi \times 2.5/n$ (20-week cycle).  }
\label{fig:djia3}
\includegraphics[height=3.2in,angle=-90]{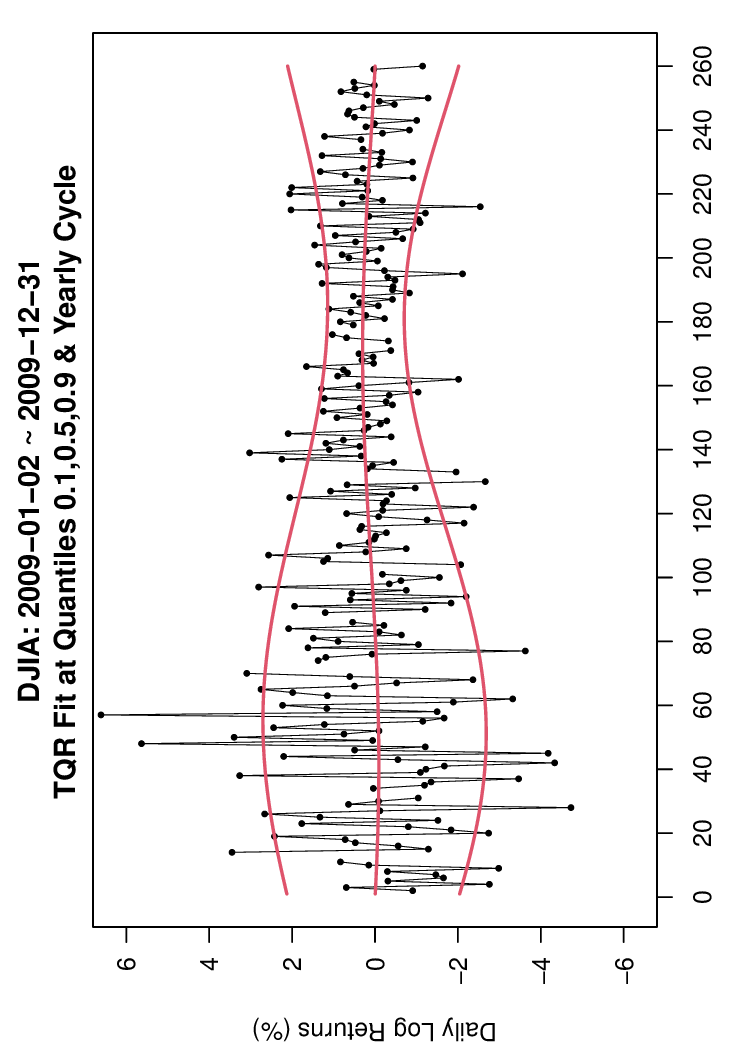} 
\includegraphics[height=3.2in,angle=-90]{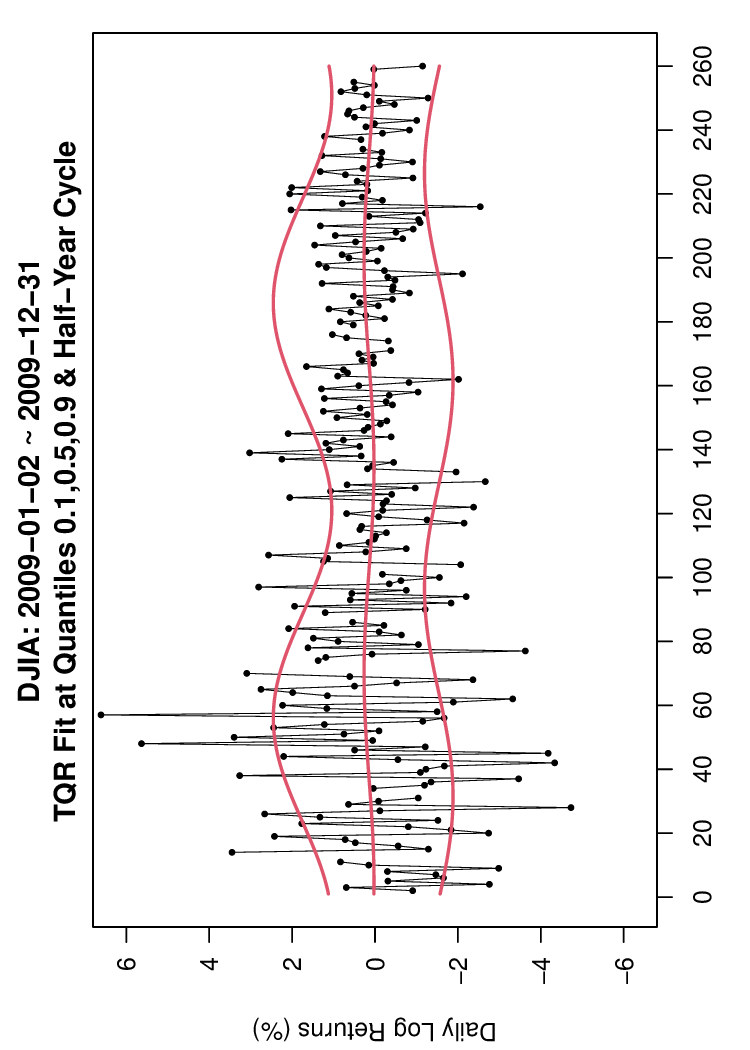} 
\centering{(a) \hspace{3.25in}(b) }\\
\caption{Daily log returns of DJIA on 260 weekdays from 2009-01-02 to 2009-12-31
and the TQR fit at $\al =0.1,0.5,0.9$ with (a) $\om = 2 \pi \times 1/n$ (52-week cycle) and 
(b) $\om = 2 \pi \times 2/n$ (26-week cycle). }
\label{fig:djia4}
\end{figure}

The results in Table~\ref{tab:DJIA} suggest that DJIA exhibits a 10-week cycle in the year 2004,  especially at higher quantiles driven by large positive returns. Figure~\ref{fig:djia3}(a) shows that the peaks and troughs of the TQR fit at quantile 0.9 are well aligned with the waves of large positive returns. In comparison, the TQR fit at quantile 0.1 in Figure~\ref{fig:djia3}(a) is apparently weaker than that at quantile 0.9, with some notable lapses in the alignment with the waves of large negative returns. This observation offers a possible explanation for the 10-week cycle having a larger $p$-value at quantile 0.1 than  at quantile 0.9 (0.2726 vs.\ 0.0036). 
In contrast, the 20-week cycle, which is harmonically related to the 10-week cycle, has  a smaller $p$-value 
0.0140 at quantile 0.1 and a larger $p$-value 0.5910 at quantile 0.9. Figure~\ref{fig:djia3}(b) reveals that not only is the corresponding TQR fit much stronger 
at quantile 0.1 than at quantile 0.9, the misalignment observed in the 10-week cycle at quantile 0.1 is also 
smoothed over in the longer 20-week cycle. See Appendix II for additional graphs of the TQR fits for the year 2004.

The results in Table~\ref{tab:DJIA}  suggest the 52-week cycle has a strong presence  in 
the year 2009 at both higher and lower quantiles representing large positive and negative returns.
As shown in Figure~\ref{fig:djia4}(a), this cycle is largely the result of the greater volatility in the first half 
of the year during  a period of financial market crash and recovery. This characteristic of the financial market 
also manifests itself in the harmonically related 26-week cycle at quantile 0.9 ($p$-value 0.0214) 
but not so much at quantile 0.1 ($p$-value 0.6410), 
while Figure~\ref{fig:djia4}(b) reveals an apparent mismatch of the TQR fit in the second peak of the cycle. The characteristic of greater volatility in the first half of the year also makes a strong showing for the 40-week cycle 
at both higher and lower quantiles ($p$-value 0.0160 at quantile 0.1 and 0.0486 at quantile 0.9), but the dominance of this pattern renders the shorter cycles of 10 weeks and 20 weeks (if any) relatively insignificant. See Appendix  II  for additional graphs of the TQR fits for the year 2009.

\section{Concluding Remarks}

By simply dropping the instances with missing values from the
problem formulation, the TQR procedure  for time series analysis is able to accommodate missing values 
seamlessly without the need for imputation.  As a result, the TQR-based statistical tools for quantile spectrum analysis, 
such as the AR estimator of the quantile spectrum and the quantile periodogram, can be extended easily
to handle the situations with missing values---it only requires that the QDFT, derived from TQR,  be scaled by 
the number of nonmissing values rather than the length of the entire time series. Simulations show that the resulting AR estimator is able to produce competitive estimates against those obtained when the missing values are imputed by various means. The resulting quantile periodogram can also be easily adopted to perform 
 calendar-based cycle analysis of financial time series without missing value imputation.

While the ability of avoiding the employment of  imputation models is an attractive advantage of the TQR-based methods  for spectral analysis in the presence of missing values, it is conceivable that this advantage extends to other trigonometric-regression-based nonlinear spectral analysis procedures such as those 
investigated by Fajardo et al.\ (2018), Chen et al.\ (2026a), and Chen et al.\ (2026b).

The computations in this article are performed in R with the help of the 
package `qfa' (version $\ge 5.1$). This package (cf.\ {\url{https://cran.r-project.org/web/packages/qfa/index.html}})
 contains an implementation of TQR, called {\tt tqr.fit()}, which allows missing values. The function {\tt tqr.fit()} is invoked internally by the function {\tt qdft()} to compute the QDFT of a univariate 
or multivariate time series with missing values coded as NA.  The quantile periodogram can be obtained
from the QDFT by  the function {\tt qdft2qper()}. The function {\tt qdft2qser()} converts 
the QDFT to the QSER, which, in turn,  can be fed to the function {\tt qspec.ar()} to produce the AR estimate 
of the quantile spectrum.

\section*{References}

{\footnotesize

\begin{description}

\item 
Brockwell, P., and Davis, R. (1991). {\it Time Series: Theory and Methods} (2nd
ed.), New York: Springer-Verlag.

\item
Chen, T., Sun, Y., and Li, T.-H. (2021). A semi-parametric estimation method for the quantile
spectrum with an application to earthquake classification using convolutional neural network.
{\it Computational Statistics and Data Analysis}, 154, article 107069.

\item
Chen, T., Li, T.-H., and Yang, W. (2026a).  The $k$-th power expectile periodogram for time series analysis.
{\it Statistics and Computing}, 36, article 250.

\item
Chen, T., Li, T.-H., Zhu, H., and Gao, W. (2026b). Expectile periodogram. {\it Computational Statistics and Data Analysis},
217, article 180337.



\item
Davis, R., and Mikosch, T. (2009). The extremogram: A correlogram for
extreme events. {\it Bernoulli}, 15, 977--1009.

\item 
Dette, H., Hallin, M., Kley, T., and Volgushev, S. (2015). Of copulas,
quantiles, ranks and spectra: an $L_1$-approach to spectral analysis. 
{\it Bernoulli}, 21, 781--831.

\item
Fajardo, H., Reisen, V., L\'{e}vy-Leduc, C., and Taqqu, M. (2018), $M$-periodogram for the analysis of long-range dependent time series. {\it Statistics}, 52, 665--683.

\item
Goto, Y., Kley, T., Van Hecke, R., Volgushev, S., Dette, H., and Hallin, M.
(2022). The integrated copula spectrum. {\it Annals of Statistics}, 50, 3563--3591.

\item
Hagemann, A. (2013). Robust spectral analysis, arXiv:1111.1965.

\item
Hurst, J. (1970). {\it The profit magic of stock transaction timing},  
Englewood Cliffs, NJ: Prentice-Hall,

\item
Hyndman, R. (2926), Package `forecast'. \url{https://cran.r-project.org/web/packages/forecast/forecast.pdf}.

\item
Jim\'{e}nez-Var\'{o}n, C., Sun, Y., and Li, T.-H. (2024). A semi-parametric estimation method for quantile coherence
with an application to bivariate financial time series
clustering. {\it Econometrics and Statistics}, \url{https://doi.org/10.1016/j.ecosta.2024.11.002}

\item
Kakizawa, Y., Shumway, R., and Taniguchi, M. (1998). Discrimination and clustering for multivariate time series. {\it  Journal of the American Statistical Association}, 93, 328--340.

\item
Katkovnik, V. (1998). Robust M-periodogram. {\it IEEE Transactions on Signal Processing},  46, 3104--3109.

\item
Knight, K. (1998). Limiting distributions for L1 regression estimators under general conditions. {\it Annals of Statistics}, 26, 755--770.

\item
Koenker, R. (2005). {\it Quantile Regression}. Cambridge, UK: Cambridge University Press.

\item
Li, T.-H. (2008). Laplace periodogram for time series analysis. {\it Journal of the American Statistical Association}, 103, 757--768.

\item
Li, T.-H. (2010). A nonlinear method for robust spectral analysis. {\it IEEE Transactions on Signal Processing}, 
58, 2466--2474.

\item
Li, T. H. (2012). Quantile periodograms. {\it Journal of the American Statistical Association}, 107, 765--776.

\item
Li, T. H. (2014). {\it Time Series with Mixed Spectra}. Boca Raton, FL: CRC Press.

\item
Li, T.-H. (2025). Quantile-crossing spectrum and spline autoregression
estimation. {\it Statistical Inference for Stochastic Processes}, 28, article 20.

\item
Li, T.-H. (2026a). Quantile Fourier transform, quantile series, and nonparametric 
estimation of quantile spectra. {\it Communications in Statistics - Simulation and Computation}, 55, 4096--4117.

\item
Li T.-H. (2026b). Spline Autoregression Method for Estimation of Quantile Spectrum.
{\it Journal of Computational and Graphical Statistics}, 35, 495--509.

\item
L\"{u}tkepohl, H. (1993), {\it Introduction to Multiple Time Series Analysis} (2nd
ed.), New York: Springer-Verlag.

\item
Moritz, S. (2026).  Package `imputeTS'. \url{https://cran.r-project.org/web/packages/imputeTS/imputeTS.pdf}.

\item
Parzen, E. (2004). Quantile probability and statistical data modeling. {\it Statistical Science}, 19, 652--662.

\item
Peligrad, M. and Utev (1997).  Central limit theorem for linear processes.
{\it The Annals of Probability}, 25.444-456.

\item
Pollard, D. (1991), Asymptotics for least absolute deviation regression estimators, {\it Econometric Theory}, 7, 186--199.

\item
Whittle, P. (1953). Estimation and information in stationary time series. {\it Arkiv f\"{o}r Matematik}, 2, 423--434.

\end{description}}

\newpage

\section*{Appendix I}

\setcounter{equation}{0}
\renewcommand{\theequation}{A.\arabic{equation}}

\setcounter{figure}{0}
\renewcommand{\thefigure}{A.\arabic{figure}}

\setcounter{table}{0}
\renewcommand{\thetable}{A.\arabic{table}}

\begin{figure}[p]
\centering
\includegraphics[height=6in,angle=-90]{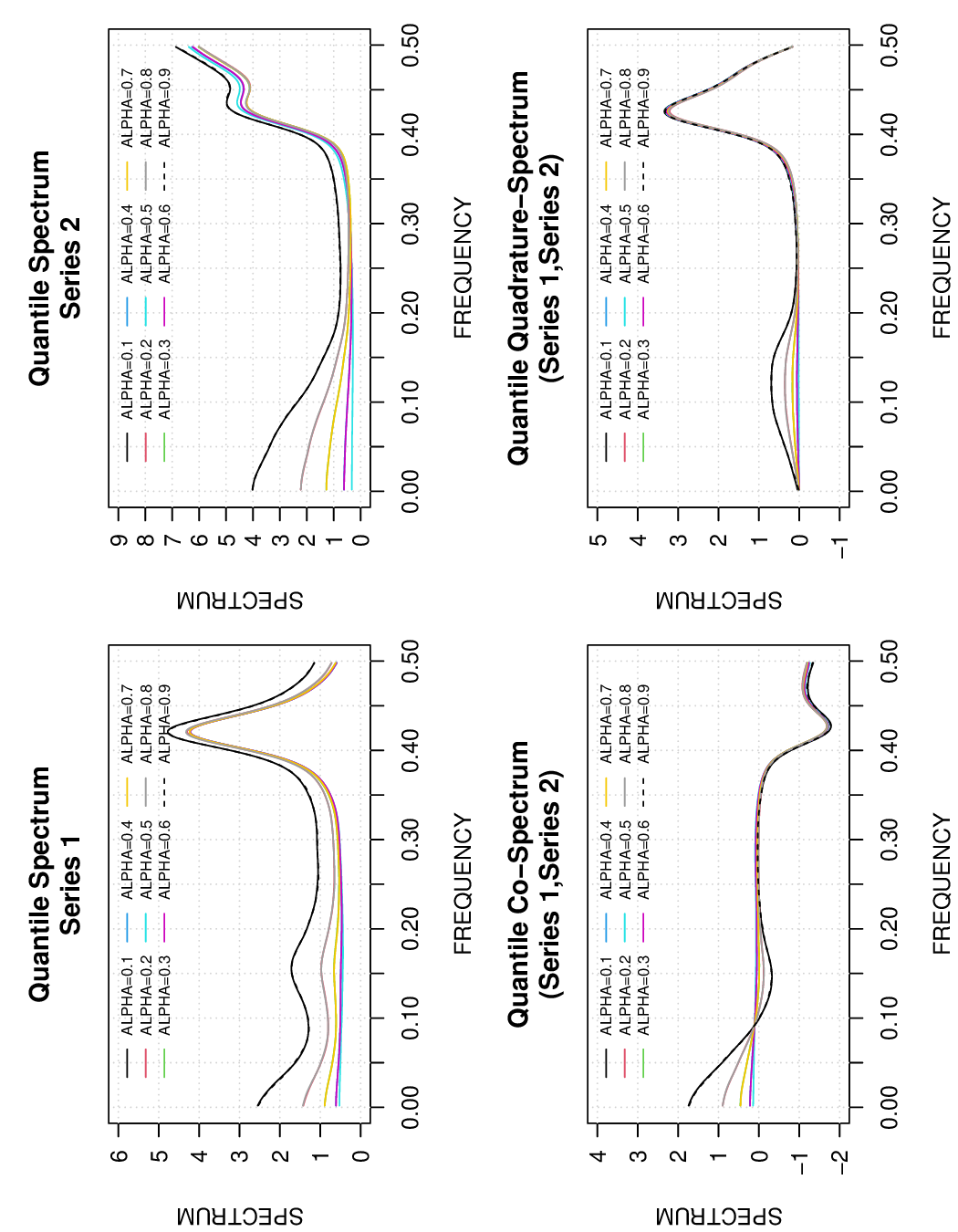}
\caption{Quantile spectrum defined by (\ref{qspec}) for the ARMA process (\ref{arma21})--(\ref{arma21b}) as function 
of  $f := \om/(2\pi)$ at quantile level $\al=0.1,0.2,\dots,0.9$.
First row, $q_{11}(\om,\al)$ and  $q_{22}(\om,\al)$.
Second row, real and imaginary part of $q_{12}(\om,\al)$.}
\label{fig:qspec:arma21}
\end{figure}

\begin{figure}[p]
\centering
\includegraphics[height=6in,angle=-90]{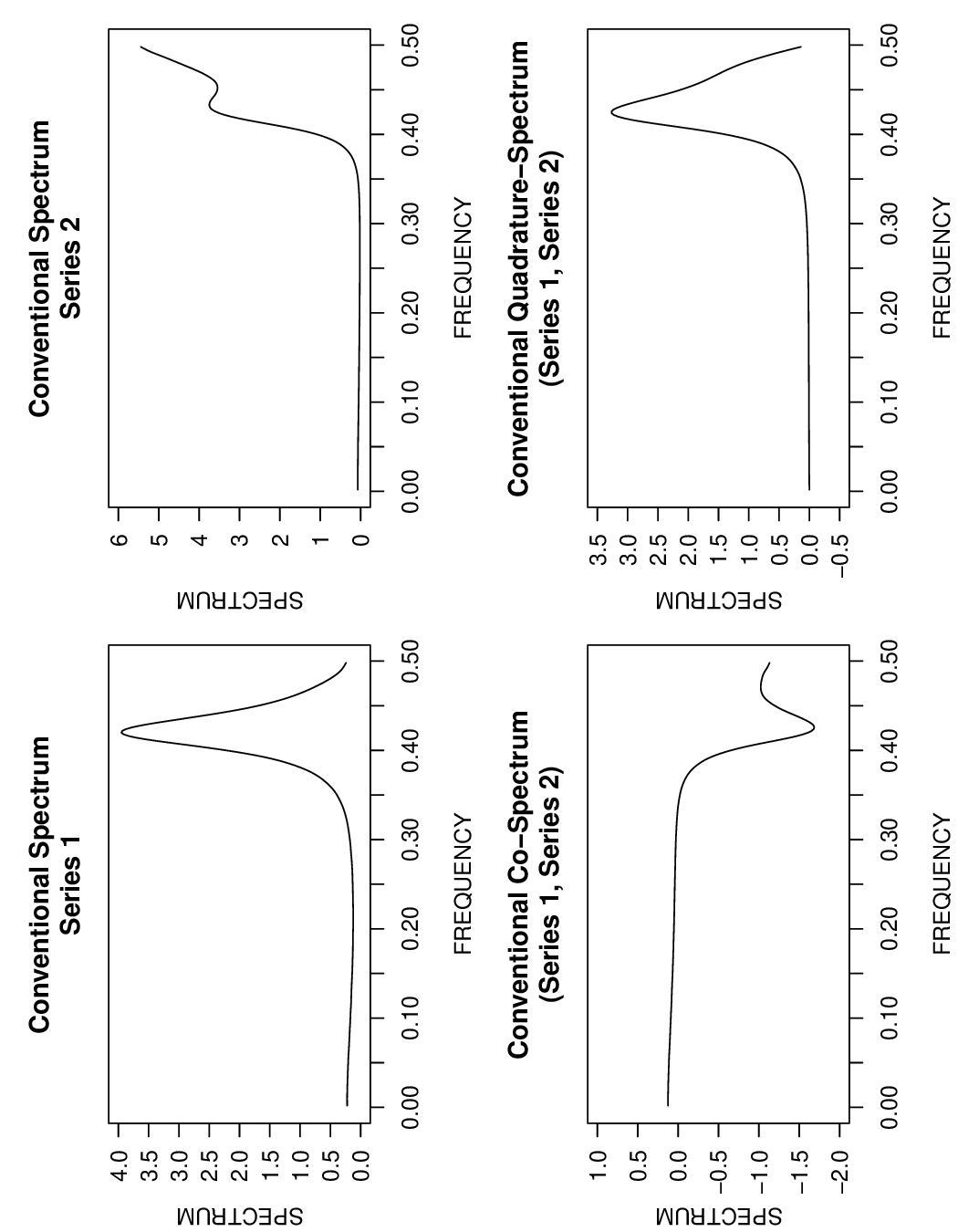}
\caption{Conventional spectrum of the ARMA process (\ref{arma21})--(\ref{arma21b}) as function 
of  $f := \om/(2\pi)$.}
\label{fig:spec:arma21}
\end{figure}

\begin{figure}[t]
\centering
\includegraphics[height=6.25in,angle=-90]{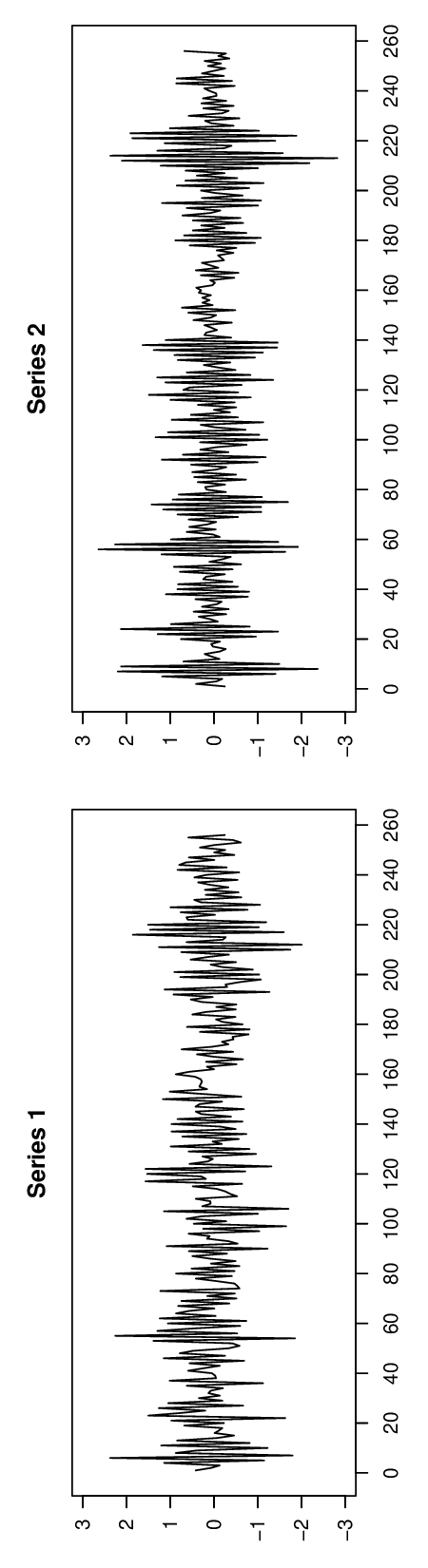}
\caption{An example of time series generated by  the ARMA process  (\ref{arma21})--(\ref{arma21b}) with $n=256$.}
\label{fig:tsplot:arma21}
\end{figure}

This appendix reports the result of a simulation study similar to that presented in Section 4 of the main body of this article but based 
on the ARMA process $\by_t := [y_{1,t},y_{2,t}]^T$ defined by
\eqn
\by_t  =   \bA_1 \, \by_{t-1} + \bA_2 \, \by_{t-2} + \bmep_t + \bB \, \bmep_{t-1},  \quad \{\bmep_t \} \sim \text{ IID } \N(\0,\bSig),
\label{arma21}
\eqqn
where 
\begin{gather}
\bA_1 :=  \left[
\begin{array}{rr}
-0.816 & 1.246 \\
0.558 & -1.107
\end{array} 
\right], \quad
\bA_2 := \left[
\begin{array}{rr}
-0.643 & 1.184 \\
0.307 & -0.203
\end{array} 
\right],  \\
\bB  :=  \left[
\begin{array}{rr}
0 & -2.496 \\
-0.400 & 0
\end{array} 
\right], \quad
 \bSig := \left[
\begin{array}{rr}
0.04 & 0.02 \\
0.02 & 0.02
\end{array} 
\right].
\label{arma21b}
\end{gather}
Figures~\ref{fig:qspec:arma21} and \ref{fig:spec:arma21} depict the quantile spectrum and the conventional spectrum of this process, respectively. Figure~\ref{fig:tsplot:arma21} shows a realization of this process with $n=256$.

Table~\ref{tab:err:arma21} contains the mean KLD of the AR estimator for estimating of the quantile spectrum
of the ARMA process  (\ref{arma21})--(\ref{arma21b}) at quantile levels $\{ \al_\ell \} = \{0.1,0.2,\dots,0.9\}$  with the same experimental settings as those in Table~\ref{tab:err}. It shows again that scaling the QDFT 
by $\nu$ in the QDFT produces a better result than scaling it by $n$. In this example, the Kalman filter works 
reasonably well for imputation, yielding the smallest mean KLD in all cases. The success of the Kalman filter
is due to a good match of the ARMA model it employs to the time series generated 
by  (\ref{arma21})--(\ref{arma21b}). Simply removing missing values from TQR offers slightly inferior 
but competitive results without the trouble of modeling for imputation. The exponentially weighted 
moving average method is less successful than the Kalman filter method for imputation because it requires
that the time series progresses more smoothly with less volatility.

\begin{table}[H]
{\footnotesize
\begin{center} 
\caption{Mean KLD  of AR Estimator for the ARMA Process  (\ref{arma21})--(\ref{arma21b})}
\label{tab:err:arma21}
\begin{tabular}{c|c|cccc|ccccccc} \toprule
    &     &  \multicolumn{4}{c|}{5\% Missing}  & \multicolumn{4}{c}{10\% Missing}    \\  
 $n$ &  Complete & (a) & (b) & (c) & (d) & \multicolumn{1}{c}{(a)}  & \multicolumn{1}{c}{(b)} & (c) & (d) \\ \midrule
 256  &  0.2444   & 0.2565  & 0.2478 & 0.2581 & 0.2454 & 0.2990  & 0.2572  &  0.2908 & 0.2489 \\
  512 &  0.1605 & 0.1716  &  0.1644  & 0.1766 & 0.1618  & 0.2163  & 0.1730  & 0.2084 & 0.1636 \\
\hline
\end{tabular} 
\end{center}
}
{\scriptsize 
\begin{center}
\begin{minipage}{5in}
Results are based on 1000 Monte Carlo runs. AR order is selected by AIC. 
(a) TQR coefficients are scaled by $n$. (b) TQR coefficients are scaled by $\nu$. (c) Missing values are imputed by exponentially weighted moving averages. (d) Missing values are imputed by predicted values from ARMA-based Kalman filter.
\end{minipage}
\end{center}
}
\end{table}

\section*{Appendix II}

\begin{figure}[p]
\centering
\includegraphics[height=3.2in,angle=-90]{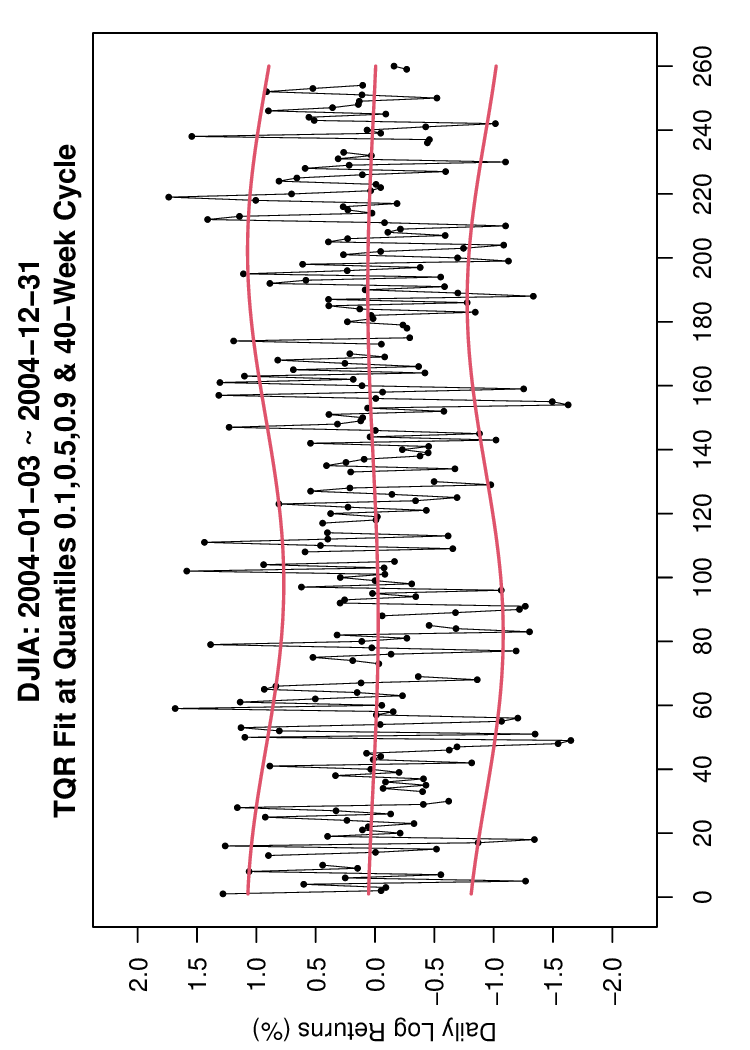} \\
\includegraphics[height=3.2in,angle=-90]{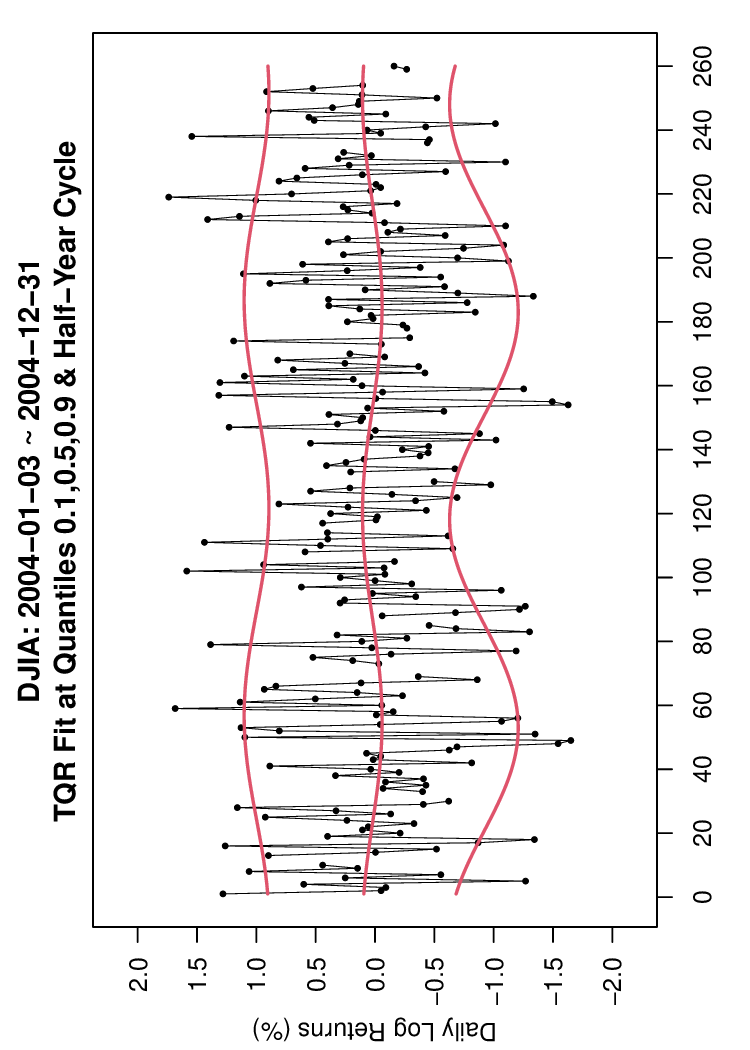} \\
\includegraphics[height=3.2in,angle=-90]{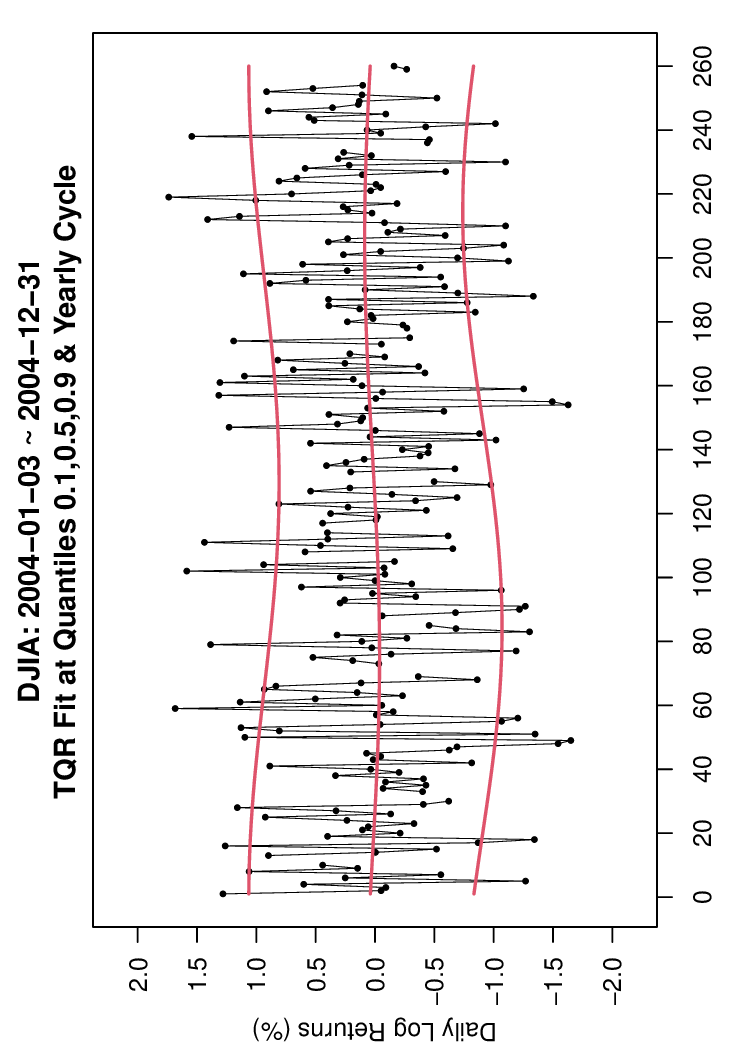}
\caption{Daily log returns of DJIA on 260 weekdays from 2004-01-03 to 2004-12-31
and the TQR fit at $\al =0.1,0.5,0.9$ with $\om = 2 \pi \times 1.25/n$ or 40-week cycle (top), 
 $\om = 2 \pi \times 2/n$  or half-year cycle (middle), and $\om = 2 \pi \times 1/n$ or yearly cycle (bottom).  }
 \label{fig:djia5}
\end{figure}

\begin{figure}[p]
\centering
\includegraphics[height=3.2in,angle=-90]{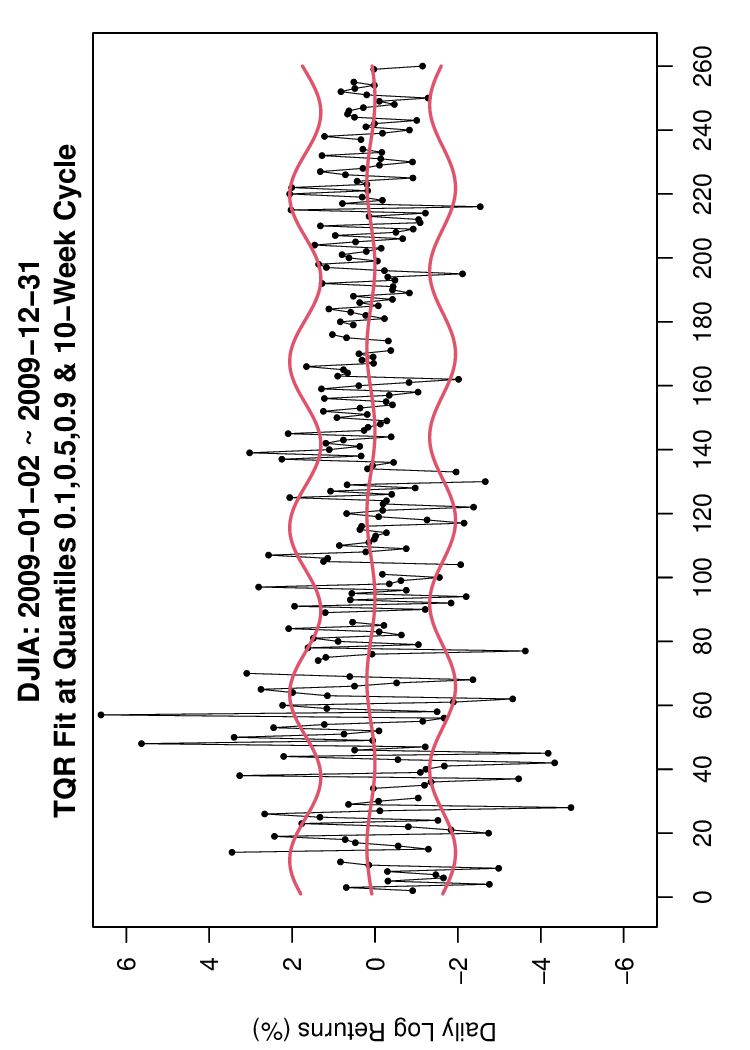} \\
\includegraphics[height=3.2in,angle=-90]{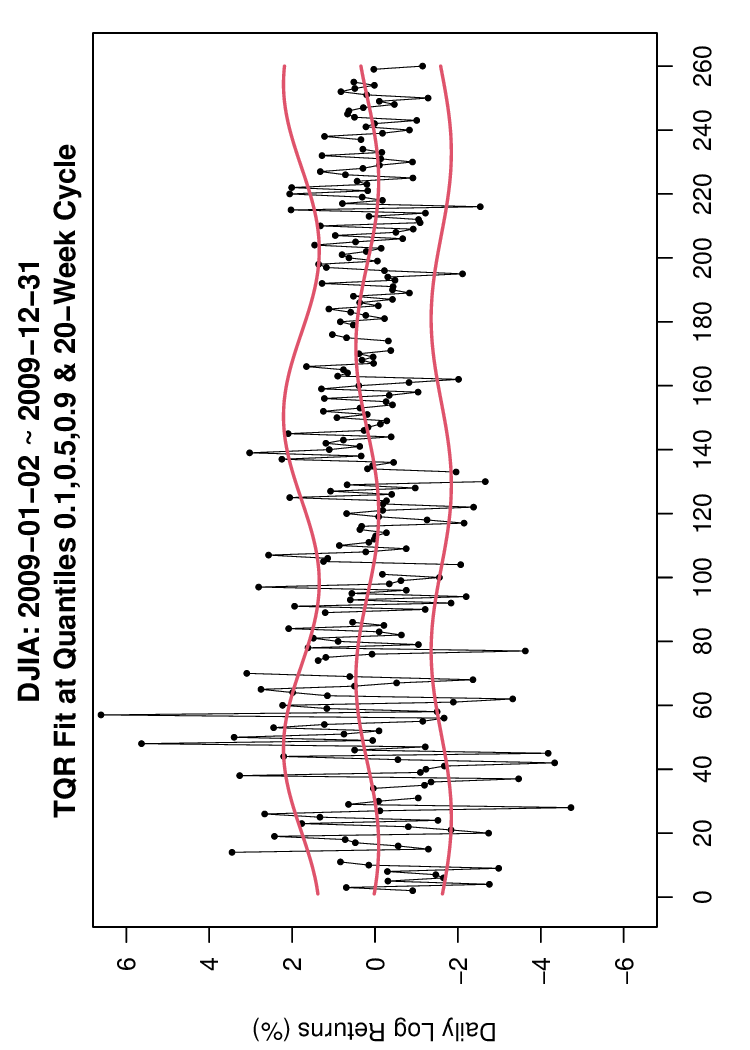} \\
\includegraphics[height=3.2in,angle=-90]{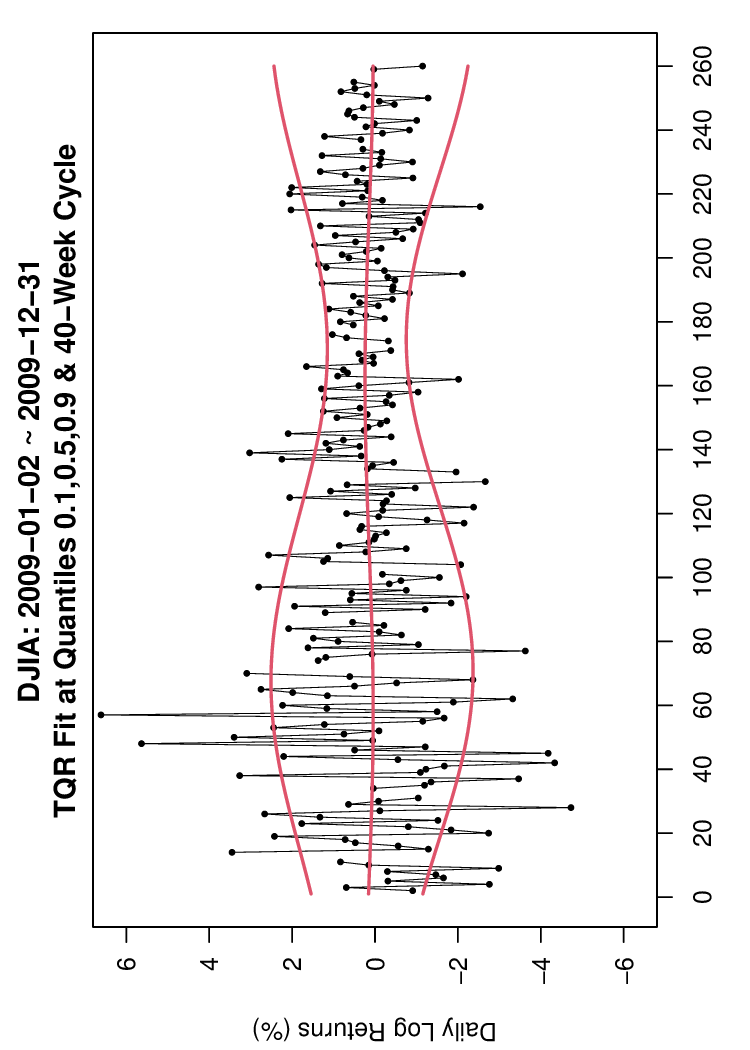}
\caption{Daily log returns of DJIA on 260 weekdays from 2009-01-02 to 2009-12-31
and the TQR fit at $\al =0.1,0.5,0.9$ with $\om = 2 \pi \times 5/n$ or 10-week cycle (top), 
 $\om = 2 \pi \times 2.5/n$  or 20-week cycle (middle), and $\om = 2 \pi \times 1.25/n$ or 40-week cycle (bottom).  }
 \label{fig:djia6}
\end{figure}

Figures~\ref{fig:djia5} and \ref{fig:djia6} in this appendix show the TQR fit to the daily log returns in year 2004 and 2009
at quantiles 0.1, 0.5 and 0.9 for the remaining cycles studied in Table~\ref{tab:DJIA} of the main body of this article, but not shown graphically. See Table~\ref{tab:DJIA}  of the main body of this article for the $p$-values of these cycles.

\end{document}